\documentclass{arxivpreprint}
\usepackage[numbers,sort&compress]{natbib}
\usepackage{amsmath,amssymb,siunitx,booktabs,ragged2e}
\setkeys{Gin}{height=0.7\textheight,keepaspectratio}
\usepackage{placeins,tabularx}
\usepackage[title]{appendix}
\begin{document}
\justifying
\fancyhead[R]{G F Pinton}

\articletype{Paper}

\title{Shear storage, heating and reverberation in the skull: an energy-conserving fluid model for
transcranial ultrasound}

\author{Gianmarco F Pinton$^{1,*}$\orcid{0000-0002-4896-1439}}

\affil{$^1$Lampe Joint Department of Biomedical Engineering, University of North Carolina at Chapel Hill and North Carolina State University, Chapel Hill, NC, USA}

\affil{$^*$Author to whom any correspondence should be addressed.}

\email{gia@email.unc.edu}


\begin{abstract}
Transcranial ultrasound is used to ablate brain tissue, open the blood--brain barrier and image the brain. Its planning
often relies on simulations that model the skull as a fluid, but bone is a solid. Near 1\,MHz the trabecular structure of the skull is comparable in size to the wavelength and converts compressional waves into shear waves even at normal
incidence. A fluid cannot support shear, so a fluid that matches the transmission either turns the converted energy into heat immediately or omits part of it. Here we add to the fluid a second, slower wave field that stores this energy.
The compressional wave transfers energy to the store at the rate at which the bone converts it to shear. The store keeps the energy in the bone, as multiple scattering keeps the shear waves, while absorption turns most of it into heat and the rest leaks out as sound. Heat and reverberation are thus two outputs of one conserved energy.
The speed and damping of the store follow from the equipartition of elastic waves and the absorption of bone, with no additional fitted constant.
In elastic simulations on micro-CT of 65 vault sites the stored energy decays with a median time constant of \SI{37}{\micro\second}.
On 50 held-out sites the store substantially improves the estimate of heat in bone. The heat and the peak temperature rise are on average 4\% too low (heat inside the bone alone 13\%), compared with 45\% and 26\% for a fluid that turns only part of this energy into heat. Raised absorption overestimates the peak rise by 134\%. The late reverberation is 2 to 3.4\,dB too strong instead of 25 to 35\,dB too weak. On clinical-resolution CT the heat is 5 to 14\% too low instead of 42 to 45\%, and the peak rise 21 to 23\% too low. The storage time and the ranking of the fluids depend on the model of voxels that mix bone and pore fluid.
One fast fluid can thus estimate both skull heating and reverberation for therapy planning and imaging.
\end{abstract}

\section{Introduction}\label{sec:intro}
Ultrasound is one of the few forms of energy that can be focused deep in the brain through the intact skull, and the
same waves that deposit energy at a focus can also form images of the brain and its blood flow. Transcranial focused
ultrasound is used for thermal ablation in the brain, and magnetic-resonance-guided
thalamotomy is now an approved treatment for essential tremor \citep{lipsman2013mrguided,elias2016randomized}. It has been tested for tumor ablation \citep{mcdannold2010transcranial,coluccia2014first} and is also used for blood--brain barrier opening \citep{hynynen2001noninvasive,abrahao2019first} and neuromodulation \citep{darmani2022noninvasive,meng2021applications}. Treatments are planned with simulations through the skull that
give the phase correction of each element and the thermal dose
\citep{clement2000hemisphere,kyriakou2014review,bancel2021comparison,clement2002noninvasive,aubry2003experimental,marquet2009noninvasive,sapareto1984thermal,pulkkinen2014numerical,kyriakou2015fullwave,mueller2017numerical,angla2023transcranial}.
However, two quantities remain difficult to predict. These are the heat deposited in the skull, which can limit a
treatment and damage the marrow \citep{connor2004patterns,pulkkinen2011simulations,mcdannold2020predicting}, and the
degradation of transcranial images by the aberration \citep{fry1978acoustical,tanter1998focusing} and reverberation
\citep{soulioti2025quantification} of the skull.

Interest in imaging the brain with ultrasound has increased rapidly with the development of functional and super-resolution imaging, both based on ultrafast plane-wave acquisition \citep{tanter2014ultrafast}. Functional ultrasound maps brain activity from changes in blood volume \citep{mace2011functional} and has been applied to newborns through the fontanelle \citep{demene2017functional} and to an adult through an acoustically transparent cranial window \citep{rabut2024functional}. Ultrasound localization microscopy resolves the microvasculature below the diffraction limit \citep{errico2015ultrafast} and has been demonstrated in the human brain through the skull \citep{demene2021transcranial}. Transcranial Doppler \citep{aaslid1982noninvasive} and three-dimensional and contrast-enhanced imaging \citep{ivancevich2008realtime,lindsey2013simultaneous} also use the temporal bone as their acoustic window. Passive mapping of microbubble emissions guides blood--brain barrier opening
\citep{jones2013transcranial,jones2018three}, and full-waveform inversion has been proposed for imaging the human brain on the basis of simulated data \citep{guasch2020fullwaveform}. The skull degrades these images by phase aberration, which defocuses the beam on transmit and on receive \citep{fry1978acoustical,tanter1998focusing,ivancevich2008realtime}, and its porosity and mode conversion lower their quality further \citep{jing2021effect}. It also degrades them by reverberation
between the skull interfaces and the transducer, which fills the image with clutter \citep{soulioti2025quantification}, as in
imaging through the abdominal wall \citep{pinton2011sources}. We have previously shown with experimentally calibrated
full-wave simulations that reverberation acts on both the transmitted and the received pulse
\citep{soulioti2025quantification}. Reverberation has received far less attention than aberration \citep{soulioti2025quantification}, but both must be
addressed to image weak and shallow targets.

Simulation tools range from finite-difference full-wave solvers \citep{pinton2009fullwave,yoon2018effects} and $k$-space
pseudospectral solvers \citep{tabei2002kspace,treeby2010kwave,treeby2012nonlinear}, some of which also solve the
elastic equations \citep{firouzi2012efficient,treeby2014modelling}, to ray, angular-spectrum, element-wise and layered
approximations \citep{leung2019rapid,leung2021transcranial,mcdannold2019elementwise,hayner2001numerical,attali2023threelayer}.
Simulations that treat bone as a fluid perform comparably. For example, in an intercomparison of eleven compressional-wave tools on common skull benchmarks, the median
differences in focal pressure and position were below 10\% and 1\,mm \citep{aubry2022benchmark}.
However, an accurate focal pressure requires a bone sound speed within 4\% of its true value
\citep{robertson2017sensitivity}. The accuracy of a planning simulation is therefore set more by the skull properties derived
from computed tomography (CT), or from magnetic resonance images converted to pseudo-CT, than by the numerical tool
\citep{aubry2003experimental,connor2002bone,pichardo2011multifrequency,marsac2017exvivo,webb2018measurements,robertson2018homogenisation,montanaro2021impact,miscouridou2022classical,leung2022comparison}.
In comparisons with hydrophone measurements, the accuracy also depends on how the transducer is modeled \citep{pasquinelli2020transducer}.

\begin{figure}[!htbp]\centering
\includegraphics[width=\linewidth]{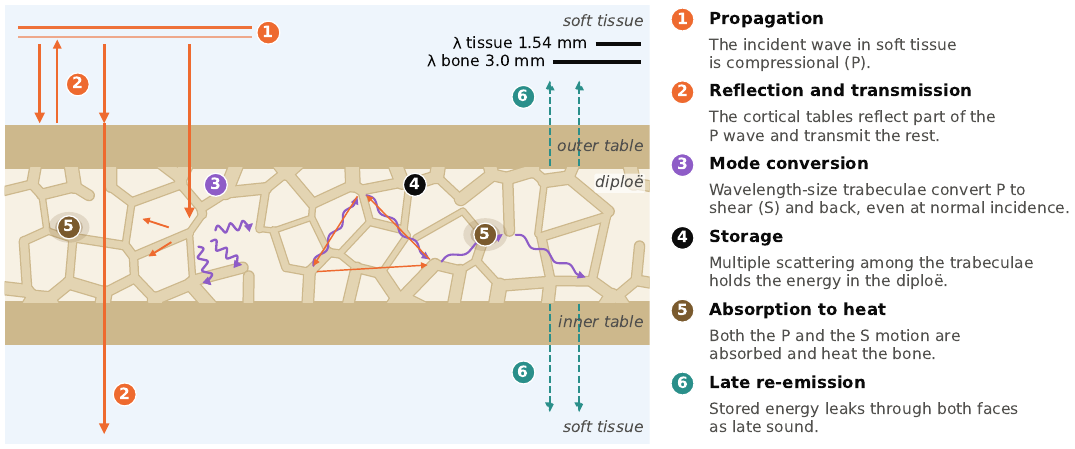}
\caption{Schematic of a 1\,MHz compressional (P) wave at normal incidence on the vault (soft tissue, outer table,
diplo\"e with trabeculae, inner table, soft tissue), with illustrative geometry and amplitudes. Numbered markers
locate the six mechanisms listed on the right. Compressional motion is orange, shear (S) purple, heat brown and late sound teal. Bars give
the 1\,MHz wavelength in soft tissue (1.54\,mm) and in bone (3.0\,mm).}
\label{fig:concept}
\end{figure}

Two physical problems limit this conversion. First, most planning tools treat the skull as a fluid because planning
requires many fast forward solves \citep{leung2019rapid,angla2023transcranial}. However, bone is an elastic solid in which the
compressional wave converts to shear at oblique interfaces
\citep{hayner2001numerical,clement2004enhanced,white2006longitudinal,pichardo2007multilayer}.
Fluid and elastic skull models differ in focal pressure \citep{jiang2020numerical} and, at oblique incidence, in bone heating \citep{treeby2015contribution}. Second, the diplo\"e between the two cortical tables is a network of trabeculae and pores whose spacing is comparable to the wavelength at therapeutic frequencies, and it scatters the wave \citep{wear2008ultrasonic,derode2005dynamic}. Figure~\ref{fig:concept}
numbers the resulting mechanisms in the order in which they act. The incident compressional (P) wave crosses the soft
tissue (1) and is partly reflected and partly transmitted by the cortical tables (2). Because heterogeneities on the scale of the wavelength in an elastic medium convert compressional to shear (S) energy over all scattering angles
\citep{turner1994radiative,ryzhik1996transport}, the conversion also occurs at normal incidence (3). Repeated
scattering among the trabeculae holds the converted energy in the diplo\"e and drives it toward equipartition (4)
\citep{weaver1982diffuse,turner1998scattering}. Both motions are absorbed and heat the bone (5), and part of the
stored energy is re-emitted later through both faces (6). A full-elastic decomposition of the skull attenuation near
1\,MHz attributes most of the loss to reflection, scattering and mode conversion and only a small fraction to
absorption \citep{pinton2012attenuation}.

Because a fluid supports only the compressional wave, it cannot convert energy to shear or hold it in a scattered shear
field (mechanisms 3 and 4). A fluid model therefore underestimates the scattering losses of trabecular bone \citep{bossy2005three}. Its attenuation can be
raised to obtain the correct transmission, and the heating can then be modeled by turning only a fraction of the
raised attenuation into heat. Neither choice reproduces the storage, absorption and re-emission of the converted energy. A raised absorption turns
all of it into heat immediately \citep{robertson2018homogenisation}, a partial heat transfer removes the rest from the simulation, and random fluctuations of the medium return it as diffuse sound \citep{pinton2009fullwave,strelitzki1998model}. In the bone, in contrast, the converted energy is first stored and then divides between heat and re-emitted sound, the late reverberation of the skull (mechanisms 4 to 6). The stored energy thus couples the two quantities that are difficult to predict, and a model that conserves this energy can predict both.

However, the trabecular structure that sets these losses is below the resolution of clinical CT. At 0.3 to
0.5\,mm the Hounsfield units give the bone fraction of each voxel and average out the microstructure
\citep{clinard2025influence}, and the map from Hounsfield units to bone
properties is itself uncertain \citep{marsac2017exvivo,webb2018measurements,webb2021acoustic}. Elastic simulation on micro-CT resolves
all the loss channels \citep{pinton2012attenuation,kilinc2025figure} at a cost far above
that of routine planning. Here we compare two combinations of map and physics (Table~\ref{tab:corners}). The first, our reference, solves the elastic equations for compressional and shear waves with absorption on micro-CT of the
vault at 65 sites (Appendix Fig.~\ref{fig:sites}) with the finite-difference solver of Pinton et al.\ \citep{pinton2012attenuation}.
In that study, simulations driven by micro-CT were compared with hydrophone and optical
interferometer measurements of the transmitted field at nine locations of a skull sample. The measured temperature rise gave one absorption time constant for cortical bone, which corresponds to 2.7\,dB/cm for compressional and 5.4\,dB/cm for shear waves, compared with a measured attenuation of
16.6\,dB/cm (13.3\,dB through about 8\,mm of bone). The late reverberation and the partition of the heat were not measured. The second, used in clinical practice, is a fluid on clinical CT. Because a clinical scan
lacks the microstructure, we assume that an elastic model on it would not recover the conversion, and we do not
simulate this case.

We first quantify the storage, absorption and leakage of the converted energy in the reference (Fig.~\ref{fig:framework}, \S\ref{sec:res-energy}) and the part of it that two fluids omit (Fig.~\ref{fig:fluids}). These are a fluid with its absorption raised by a global factor (raised-absorption fluid) and an absorbing fluid that turns only part of the removed power into heat (partial-heat fluid). The latter is a common technique in thermal planning for therapeutic applications, where the wave is attenuated by the total loss of the bone and the heat is calculated with a separate absorption coefficient \citep{mcdannold2020predicting,angla2023transcranial}. We then develop the energy-conserving fluid, which adds a shear store (\S\ref{sec:shearstore}). The store is a second, slower wave field that receives energy from the compressional wave at the local conversion rate. It keeps this energy in the bone, absorbs most of it over tens of microseconds and re-emits the rest as sound. The store adds no fitted constant, because its speed, damping and coupling follow from the equipartition of the elastic bone, the absorption of the reference and the conversion rate of the base medium. Because the store is a scalar field added to a fluid solver, it brings this physics into planning without an elastic simulation.

This physical basis substantially improves the estimate of heat deposition in bone. On 50 held-out vault sites with micro-CT input the mean error in the deposited heat is $-3.6\%$, or $-13.4\%$ inside the bone alone, compared with $-45.0\%$ for the partial-heat fluid. The mean error in the peak temperature rise is $-4.3\%$, compared with $-25.6\%$ for the partial-heat fluid and $+134.2\%$ for the raised-absorption fluid (\S\ref{sec:res-grtest}). The same store, without separate adjustment, gives late reverberation levels within 2.0 to 3.4\,dB of the reference on average, whereas the partial-heat fluid underestimates them by 25 to 35\,dB. Of the three fluids, only the energy-conserving fluid reproduces both the heat and the late reverberation to this accuracy. We also test the fluid with clinical-resolution CT at 0.3, 0.5 and 1.0\,mm (\S\ref{sec:res-clinical}). Finally, we estimate how the heating errors change with the aperture (\S\ref{sec:res-aperture}) and compare the fluids in therapy and imaging on the full skull (\S\S\ref{sec:res-apps} and~\ref{sec:res-imaging}).

\begin{table}[!htbp]\centering\small
\caption{Map and physics of transcranial simulation. Columns give the CT map and rows the physics. Numbers in
parentheses are the mechanisms of Fig.~\ref{fig:concept}.}
\label{tab:corners}
\renewcommand{\arraystretch}{1.1}
\begin{tabularx}{\linewidth}{@{}>{\raggedright\arraybackslash}p{0.13\linewidth}
  >{\raggedright\arraybackslash\hsize=1.12\hsize}X>{\raggedright\arraybackslash\hsize=0.88\hsize}X@{}}
\toprule
 & \multicolumn{2}{c}{CT map} \\
\cmidrule(l){2-3}
Physics & Micro-CT, tables and trabeculae resolved & Clinical CT, trabeculae averaged out \\
\midrule
Elastic with absorption &
\textbf{Elastic reference.} Resolves (1) to (6). Reference for all comparisons
(\S\ref{sec:res-conversion}, \S\ref{sec:res-energy}). &
\textbf{Not simulated.} The trabeculae are absent, and we assume that (3) and (4) are lost. \\
\addlinespace
Fluid with absorption &
\textbf{Fluids without shear waves} (\S\ref{sec:fluidbalance}). Only the energy-conserving fluid keeps (4) and (6).
Development and 50 held-out sites (\S\ref{sec:res-naive}, \S\ref{sec:res-grtest}). &
\textbf{Clinical practice.} Partial-heat and energy-conserving fluids at 0.3, 0.5 and 1.0\,mm
(\S\ref{sec:res-clinical}). \\
\bottomrule
\end{tabularx}
\end{table}

\section{Theory}\label{sec:theory}

\subsection{Elastic reference}\label{sec:elastic}
The elastic reference solves the isotropic elastic equations in velocity--stress form on the micro-CT bone fraction $f$
of \S\ref{sec:sims} (Fig.~\ref{fig:framework}a),
\begin{equation}
  \rho\,\partial_t\mathbf v=\nabla\!\cdot\boldsymbol\sigma-\gamma\rho\,\mathbf v,\qquad
  \partial_t\boldsymbol\sigma=\lambda(\nabla\!\cdot\mathbf v)\,\mathbf I+\mu\bigl(\nabla\mathbf v+\nabla\mathbf
v^{\mathsf T}\bigr),
  \qquad \gamma=2\alpha_0c_bf,
  \label{eq:elastic}
\end{equation}
where $\mathbf v$ is the particle velocity, $\boldsymbol\sigma$ the stress, $\rho$ the density, $\lambda$ and $\mu$
the Lam\'e moduli and $\gamma$ a damping rate on all velocity components. The constant
$\alpha_0=\SI{2.7}{\decibel\per\centi\meter}$ is the longitudinal absorption of cortical bone at 1\,MHz measured by
infrared thermography \citep{pinton2012attenuation}, and $c_b=\SI{3000}{\meter\per\second}$ and
$c_{s,b}=\SI{1500}{\meter\per\second}$ are the cortical compressional and shear speeds. Attenuation coefficients enter the equations in nepers per meter. A cell of bone fraction $f$
mixes linearly the Lam\'e moduli and densities of cortical bone and soft tissue (Appendix~\ref{app:maps}). The
P-wave modulus of the cell is then $M(f)=(1-f)\rho_wc_w^2+f\rho_bc_b^2$, with the soft-tissue density
$\rho_w=\SI{1000}{\kilogram\per\cubic\meter}$ and speed $c_w=\SI{1540}{\meter\per\second}$ and the cortical density
$\rho_b=\SI{1850}{\kilogram\per\cubic\meter}$. The pores, air in the dry specimen, are filled with lossless
soft tissue, which we call the pore fluid. The energy balance is \citep{auld1990acoustic}
\begin{equation}
  \partial_t\,(K+W)+\nabla\!\cdot\mathbf J=-P_d,\qquad K=\tfrac12\rho|\mathbf v|^2,\quad
  \mathbf J=-\boldsymbol\sigma\cdot\mathbf v,\quad P_d=2\alpha_0c_bf\,\rho|\mathbf v|^2,
  \label{eq:energy}
\end{equation}
with $K$ the kinetic energy density, $W$ the strain energy density, $\mathbf J$ the energy flux and $P_d$ the
dissipated power density, which is the heat. Because $P_d$ depends only on $|\mathbf v|^2$, compressional and shear
motion are absorbed at the same rate per unit kinetic energy. In a homogeneous region the strain energy separates
into a compressional and a shear part,
\begin{equation}
  W_P=\tfrac12(\lambda+2\mu)(\nabla\!\cdot\mathbf u)^2,\qquad W_S=\tfrac12\mu|\nabla\times\mathbf u|^2,
  \label{eq:wpws}
\end{equation}
with $\mathbf u$ the displacement. The two parts exchange energy only where the material properties change, at the
solid--pore interfaces of the diplo\"e and at the faces of the tables (Fig.~\ref{fig:framework}b, d). A fluid has
$K$, $W_P$ and the energy flux $p\mathbf v$, with $p$ the pressure, but no $W_S$.

\subsection{Fluid models without a shear store}\label{sec:fluidbalance}
Here we consider a fluid on the same bone fraction. It keeps in its compressional field the energy that the elastic bone moves
from $W_P$ into $W_S$, and it over-transmits. The elastic bone absorbs this converted energy, converts it back or
loses it as leaky guided waves \citep{viktorov1967rayleigh,aki2002quantitative,sugino2021experimental}. A fluid model must represent the
direct pass, which is the first transit of the coherent wave through the bone, and the storage, absorption and re-emission of the converted energy. The direct pass requires a sink that removes the converted power from the compressional field.
With $I$ the local intensity, the fluid absorbs the power density
\begin{equation}
  q_{\rm tot}=2\bigl(\alpha_{\rm heat}+\alpha_{\rm ext}\bigr)I,
  \label{eq:qtot}
\end{equation}
where $\alpha_{\rm heat}$ contains the intrinsic absorption and the part of the conversion that heats the bone
promptly, and the extinction $\alpha_{\rm ext}$ the part that does not. The sink plays the role of the conversion
term in the coherent loss rate $1/\ell=1/\ell_s+1/\ell_{\rm conv}+1/\ell_a$ of multiple-scattering theory
\citep{foldy1945multiple,waterman1961multiple,turner1994radiative}, which sums scattering, conversion and absorption. Because the pores resolved
on the grid still scatter in the fluid, the sink represents only the conversion and the scattering below the grid.

The fluids that we compare are built on this sink. The naive fluid has only the intrinsic absorption of the bone ($k_{hp}=k_{xp}=0$ in Eq.~\eqref{eq:model}) and over-transmits. The raised-absorption fluid is the naive fluid with its absorption raised by a factor $1+k$, and it has $\alpha_{\rm ext}=0$. When it matches the transmission it immediately deposits as heat the energy that the elastic bone stores (\S\ref{sec:res-single}). The partial-heat fluid has $\alpha_{\rm ext}>0$ and can match the transmission. However, the power removed by its extinction is not retained in the simulation, so it underestimates both the bone heat and the late sound (Appendix~\ref{app:transport}). The energy-conserving fluid of \S\ref{sec:shearstore} adds to the partial-heat fluid a shear store that keeps this energy.

\subsection{Reservoir model of the converted energy}\label{sec:reservoir}
The converted energy does not leave the bone instantaneously. We describe its diffuse field as one reservoir of
energy $E_s$, filled by the converted power $P_c(t)$ and emptied by absorption at the rate $\Gamma_a$ and by leakage
into the soft tissue at the rate $\Gamma_r$,
\begin{equation}
  \frac{dE_s}{dt}=P_c(t)-\bigl(\Gamma_a+\Gamma_r\bigr)E_s .
  \label{eq:reservoir}
\end{equation}
Because the heat $\Gamma_aE_s$ and the re-emitted power $\Gamma_rE_s$ are both proportional to $E_s$, the bone heat and
the late reverberation are two outputs of the same stored energy. They decay at the same rate if $\Gamma_r$ is
constant in time, and \S\ref{sec:res-energy} tests this in the elastic reference. Two properties of the reservoir follow from the
elastic equations. First, a diffuse field in an elastic solid holds its strain energy in the ratio
\citep{weaver1982diffuse}
\begin{equation}
  \frac{W_S}{W_P}=2\Bigl(\frac{c_b}{c_{s,b}}\Bigr)^3=16
  \label{eq:equip}
\end{equation}
for cortical bone, and in a larger ratio in porous cells, where the shear modulus falls faster with $f$ than the
P-wave modulus. For an unbounded solid the shear share is then $16/17=0.941$, and the virial theorem gives a kinetic share of 1/2. In the porous bone this shear share is a guide, because the ratio rises with porosity and the surfaces and the pore fluid also change the balance.
Second, the dissipation of Eq.~\eqref{eq:energy} then gives the absorption rate
\begin{equation}
  \Gamma_a=2\alpha_0c_b\langle f\rangle_K ,
  \label{eq:gammaa}
\end{equation}
where $\langle f\rangle_K$ is the bone fraction weighted by the kinetic energy. However, the leakage is not fixed by the
elastic equations. Diffusion of the stored energy to the faces of the bone \citep{weaver1990diffusivity}, which has been measured for
ultrasound in human trabecular bone \citep{aubry2008recurrent}, makes it scale as $1/h^2$ with
the bone chord $h$. Thin bone
should thus re-emit a larger share of its stored energy than thick bone.
For an exposure of seconds, much longer than the lifetime $1/(\Gamma_a+\Gamma_r)$, the reservoir dissipates the fraction $\Gamma_a/(\Gamma_a+\Gamma_r)$ of the converted power.
A fluid must therefore store the converted energy and absorb and re-emit it at these rates.

\subsection{Energy-conserving fluid}\label{sec:shearstore}\label{sec:model}
The energy-conserving fluid has a base medium that propagates the compressional wave and removes the converted power
from it, and a shear store that receives this power. The base medium takes the linear mixture of the elastic
reference, $\rho=\rho_w+(\rho_b-\rho_w)f$ and $M(f)$. A partial-volume cell then has the compressional impedance of the
elastic cell it replaces. Its absorption maps are
\begin{equation}
  \alpha_{\rm heat}=\alpha_{\rm int}+k_{hp}\,(1-f_a)\,B,\qquad \alpha_{\rm int}=\alpha_0 f_a\,\frac{c_b}{c},\qquad
  \alpha_{\rm ext}=k_{xp}\,(1-f_a)\,E,
  \label{eq:model}
\end{equation}
with $c$ the local sound speed and $f_a$ the absorption fraction, which equals $f$ on micro-CT and is the clinical
bone fraction before surface sharpening (\S\ref{sec:sims}). The intrinsic term is the absorption of the reference
written as a spatial rate and has no free constant. The other two terms are the conversion. Their factor $1-f_a$ is
empirical and grows with the pore volume that the beam crosses. Because it is linear, it is conserved by the blur
of a clinical scanner. The pore heat $\alpha_{hp}=k_{hp}(1-f_a)B$ acts on the between-tables mask $B$, which lies
between the two tissue-facing table surfaces. The extinction acts on the extinction envelope $E$, which reaches about
0.7\,mm into the soft tissue on either side of the bone (Appendix~\ref{app:masks}). The constants $k_{xp}$ and $k_{hp}$ are the only fitted constants of
the energy-conserving fluid (\S\ref{sec:protocol}).

The base medium alone removes the converted power. To keep it, we add the shear store, a second scalar field $p_s$
with its own velocity $\mathbf w$ that is coupled to the pressure by an exchange rate $b$,
\begin{equation}
  \rho\,\partial_t\mathbf v=-\nabla p,\quad
  \partial_t p=-M\nabla\!\cdot\mathbf v-b\,p_s,\quad
  \rho\,\partial_t\mathbf w=-\nabla p_s,\quad
  \partial_t p_s=-K_s\nabla\!\cdot\mathbf w+b\,\frac{K_s}{M}\,p-\gamma\,p_s ,
  \label{eq:store}
\end{equation}
where $K_s=\rho c_\star^2$ is the modulus of the store, $c_\star$ its speed and $\gamma$ its damping rate, and the
absorption of the pressure is omitted. The energy density
$e=p^2/(2M)+\rho|\mathbf v|^2/2+p_s^2/(2K_s)+\rho|\mathbf w|^2/2$ obeys
\begin{equation}
  \partial_t e+\nabla\!\cdot\bigl(p\,\mathbf v+p_s\mathbf w\bigr)=-\frac{\gamma\,p_s^2}{K_s},
  \label{eq:energyid}
\end{equation}
because the exchange terms $-bp\,p_s/M$ in the pressure energy and $+bp\,p_s/M$ in the store energy cancel locally for
either sign of $b$. The only energy loss of the store is its damping, which is heat. On the store mask the pressure
keeps only the intrinsic absorption $\alpha_{\rm int}$, the exchange replaces the conversion terms, and the heat is
\begin{equation}
  q=2\alpha_{\rm int}I+\frac{\gamma\,p_s^2}{K_s}.
  \label{eq:qstore}
\end{equation}
Because the store moves the converted energy itself, the time integral of $q$ is the heat to full decay. In each cell the store is
filled at the whole conversion rate of the base medium, $\Gamma_c=2c(\alpha_{hp}+\alpha_{\rm ext})$.

The exchange rate $b$ follows from Fermi's golden rule \citep{sakurai2017modern}, in which a
weakly coupled wave loses energy at a rate proportional to the density of states of the modes that receive it. Because
$c_\star<c$, the store wave is shorter than the pressure wave at the same frequency. An exchange of one sign couples
the two fields mainly at equal wavenumbers and removes at most 0.17\,dB in two dimensions
(Appendix~\ref{app:goldenrule}). We therefore give $b$ an independent random sign in each cell. This disorder couples
the pressure wave to all store modes at its frequency, as the trabeculae couple the coherent compressional wave to
shear waves in the elastic bone. In the normalized fields $p/\sqrt M$ and $p_s/\sqrt{K_s}$ the exchange turns energy from one field into the other at
the angular rate $\Omega=|b|\sqrt{K_s/M}$. The coherent pressure field then loses energy to the store at the rate $\Gamma_{ps}$, and the diffuse store returns it at the rate $\Gamma_{sp}$, with
\begin{equation}
  \Gamma_{ps}=\tfrac14\,\Omega^2\Delta x^3g_s,\qquad \Gamma_{sp}=\frac{\Gamma_{ps}}{N},\qquad N=\frac{g_s}{g_p},
  \label{eq:goldenrule}
\end{equation}
where $\Delta x$ is the cell size, which is the correlation length of the random sign, and $g_s$ and $g_p=4\pi f_0^2/c^3$ are the densities of states per unit volume and frequency of the store and of the
pressure field at the drive frequency $f_0$ (Appendix~\ref{app:goldenrule}). The power exchanged
between the pressure field and the store is then proportional to the difference of their energies per mode, as between weakly coupled oscillators
\citep{lyon1962power}, and the store behaves as a subsystem of statistical energy analysis.
Setting $\Gamma_{ps}$ equal to the conversion rate $\Gamma_c$ in each cell gives
\begin{equation}
  \Omega^2=\frac{4\Gamma_c}{\Delta x^3g_s},
  \label{eq:omega}
\end{equation}
with $g_s$ computed on the lattice of the store. The store thus extracts from the coherent beam the power that the base medium removes. The coupling is
weak when $\Omega\ll2\pi f_0$, and Appendix~\ref{sec:gridexample} checks this condition on the solver grid.

In a closed system without damping the diffuse field relaxes to $E_s/E_p=N$, with $E_p$ the energy of the pressure field. Because the number of modes at a given frequency grows as the cube of the
wavenumber, $N=(c/c_\star)^3$ in the continuum, and $c_\star=c/16^{1/3}$ gives the elastic equipartition ratio
$N=16$ of Eq.~\eqref{eq:equip}. However, a finite-difference lattice has more states near its zone boundary than the continuum. The realized $N$ therefore exceeds 16 (Appendix~\ref{sec:gridexample}), and the pressure field also loses energy through the faces of the bone, so the store holds a larger share of the late energy than shear does in the elastic bone. The damping is the rate $\gamma=2\alpha_0c_bf$ of the reference. The exchange, speed and damping of the store are thus set by the base medium, the equipartition ratio and the absorption of the reference, and no constant of the store is fitted. The store occupies the bone mask grown by two cells into the soft tissue, and these halo cells take the damping of the nearest bone cell. Because the store also fills the pores inside this mask, where an elastic medium has no shear, it represents the diffuse energy averaged over bone and pore and not the local shear field. The masks and the halo were chosen on the development sites (Appendices~\ref{app:masks} and~\ref{app:gr-ablation}).

\section{Methods}\label{sec:methods}

\subsection{Skull sites, inputs and simulations}\label{sec:sims}
The bone geometry is a public whole-skull micro-CT at \SI{125}{\micro\meter} of a dry skull scanned in air
\citep{kirchner2022halle}. The bone fraction $f$ of each voxel is the Hounsfield-unit (HU) ramp
\[
  f=\min\bigl\{1,\max\bigl[0,(\mathrm{HU}-700)/(1973-700)\bigr]\bigr\},
\]
where 700\,HU is a clinical-CT bone threshold and 1973\,HU is the reconstruction maximum of the scan. Porosity is $1-f$,
and the model fills the air-filled pores of the dry specimen with pore fluid, the lossless fluid of the soft tissue.
Because the ramp maps partial-volume bone below 700\,HU to pore fluid, $f$ keeps 0.57 to 0.75 of the linear partial-volume bone volume over six sites. The mean diploic $f$ is 2 to 3 times lower at the three of these sites where it was measured, and the most frequent value in dense cortical bone is $f=0.75$ to 0.89.
All fluids and the elastic reference use this $f$, and the stored energy and the partition of the absorbed energy
depend on it.

Beam-aligned slabs of $16\times16\times23$\,mm are extracted at 101 sites of this skull, 95 on the vault (Appendix Fig.~\ref{fig:sites}) and six on the temporal squama, which lie outside the scope of the model. On 15 development sites (va) the
base medium was fitted and the shear store designed. The 50 held-out sites (vb, vc) and 30 additional
sites (vd) were then drawn at random from the vault, in nearly equal numbers from the tertiles of the on-axis bone chord $h$
(the outer-to-inner-table distance on the beam axis). Their incidence is at most \ang{8}, and they lie at least 8\,mm from all earlier sites. The letters label the sets of sites. Because two additional sites, vd04 and vd08, lie within 8\,mm of va04 and va05, their results are given
on 30 and on 28 sites. 

\begin{figure}[!htbp]\centering
\includegraphics[width=\linewidth]{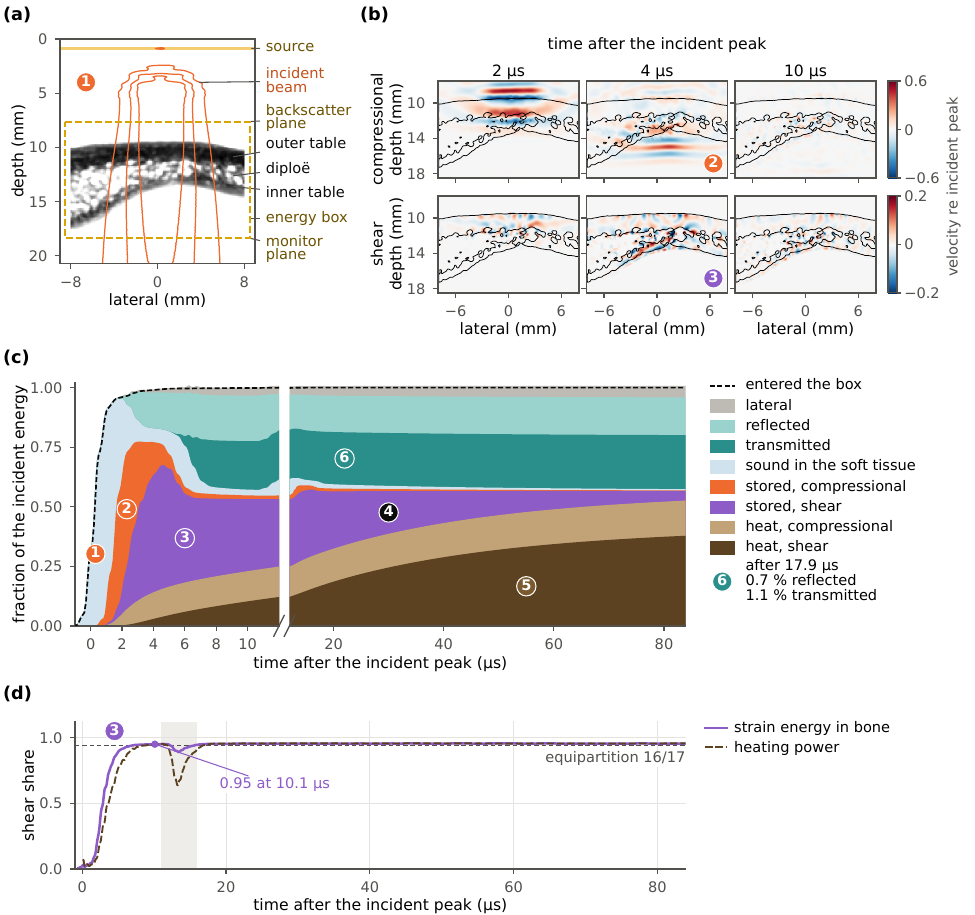}
\caption{(a) Micro-CT bone fraction $f$ at va01 on the beam-axis plane with the source
band, the incident beam (bone-free peak envelope at 25, 50 and 75\% of its maximum) and the energy box (dashed) between
the backscatter plane at 7.6\,mm and the monitor plane at 18.4\,mm, $|x|,|y|\le8.5$\,mm. (b) Compressional ($v_P$, top)
and shear ($v_S$, bottom) particle velocity of the elastic reference at 2, 4 and \SI{10}{\micro\second} after the
incident peak, relative to the incident peak, bone outline at $f=0.5$. (c) Stacked fractions of the incident energy
$E_{\rm inc}$ against time after the incident peak, axis expanded below \SI{12}{\micro\second}. From the bottom, shear
and compressional heat and stored energy, sound in the soft tissue of the box, then transmitted, reflected and lateral
energy. Dashed, the energy that has entered the box. Marker 6, late reflected and transmitted energy after
\SI{17.9}{\micro\second}. (d) Shear share of the bone strain energy and of the heating power, equipartition (16/17)
dashed, return of the clamped source planes shaded. Numbered markers refer
to Fig.~\ref{fig:concept}.}
\label{fig:framework}
\end{figure}

The elastic reference solves Eq.~\eqref{eq:elastic}, with compressional (P) waves, shear (S) waves of both polarizations and absorption, at the native resolution of the micro-CT (Appendix~\ref{app:reference}). A measured 1\,MHz transducer field drives it, and a bone-free run gives the incident field. Times are given after the incident peak of the bone-free run on the backscatter plane, 2\,mm in front of the bone. The references run for \SI{90}{\micro\second} inside absorbing layers. Their heat is continued to full decay with an exponential fitted to the dissipated power over the last \SI{30}{\micro\second}, which adds 2.9 to 12.9\% at the development sites. Two variants of the reference test its assumptions about the bone (\S\ref{sec:res-sensitivity}). The first gives the voxels that contain both bone and pore fluid Hashin--Shtrikman moduli \citep{hashin1963variational}, no shear stiffness below $f=0.25$, and a shear loss with the quality factor of solid bone. The second uses a bone map that conserves the partial-volume bone.
At va01 the full velocity field gives the three-dimensional energy balance in a box around the bone (Fig.~\ref{fig:framework}a, Appendix~\ref{app:budget}).

The fluids are solved in the same geometry with a heterogeneous finite-difference full-wave solver
\citep{pinton2009fullwave,pinton2026fw2ultra} (fullwave2-ultra, available at
\url{https://github.com/pinton-lab/fullwave2-ultra}) at 6 points per wavelength
(\SI{257}{\micro\meter} cells). 
Their sound speed, density and absorption follow the bone fraction (Fig.~\ref{fig:inputs}a, d, e, g--i), and the
energy-conserving fluid adds the store of Eq.~\eqref{eq:store} with its own mask, speed, damping and exchange rate
(Fig.~\ref{fig:inputs}c, f, j--l, Appendix~\ref{app:maps}).

For clinical input a CT is forward-modeled from each slab with Gaussian point-spread functions of 0.3, 0.5 or
1.0\,mm in-plane width, resampled to the clinical voxel and mapped back to $f$ (Appendix~\ref{app:clinical}). %
Ten Richardson--Lucy iterations \citep{richardson1972bayesian,lucy1974iterative} deconvolve it into the absorption
fraction $f_a$ of Eq.~\eqref{eq:model}, which sets the absorption maps and the masks $B$ and $E$. Sharpening the two tissue-facing surfaces
by $f\mapsto f^4/[f^4+(1-f)^4]$ within two cells gives the $f$ that sets the sound speed, density, store mask and
store damping. The 0.5\,mm fraction keeps the cortical tables but not the trabeculae (Fig.~\ref{fig:inputs}a,
Appendix~\ref{app:clinical}). %
Because we did not run the elastic reference on clinical input (Table~\ref{tab:corners}), the clinical results compare fluids
on clinical input with the elastic reference on micro-CT.

\subsection{Observables and tolerances}\label{sec:obs}
The fluids are compared with the elastic reference by 12 metrics of the particle velocity on the central plane and of
the heat in a fixed box around the bone (Appendix~\ref{app:scoring}). Five describe the direct pass and the early
reverberation. They are the insertion loss IL of the on-axis focal velocity envelope relative to the bone-free run, for which a positive error means that the fluid transmits too much, and the backscatter tail, off-axis backscatter, transmitted coda and specular echo of Table~\ref{tab:reverb}. Four
describe the late reverberation. They are the backscattered and transmitted levels over 30 to \SI{84}{\micro\second} and
their decay rates between 20 and \SI{60}{\micro\second}. The last three are the heat in the box and the peak and lateral full
width at half maximum (FWHM) of the temperature rise from the Pennes equation \citep{pennes1948analysis} after 10\,s
without perfusion.

The tolerances are 10\% for IL, heat, peak rise and FWHM, \SI{3}{\decibel} for the late levels, \SI{0.05}{\decibel\per\micro\second} for the decay rates and 1.5 to 3\,dB for the early reverberation. The early-reverberation tolerances lie above the change between two reference grids where it was measured (Table~\ref{tab:reverb}). Errors of IL, heat and temperature are log ratios of model to reference, reported as a mean percentage $100[\exp(\bar e)-1]$ and as 100 times the rms log ratio. The other errors are differences. A mean error is within tolerance if its magnitude is below one tolerance. For each fluid and metric we report the mean error over sites with its 95\% Student-$t$ interval, the rms error and the interquartile range of the sites. Site by site, the fluids are compared by the paired difference of their absolute errors in tolerance units, which was pre-registered (\S\ref{sec:protocol}). Three further statistics were defined after the test. They are a Wilcoxon signed-rank test of this difference with Holm correction over the 12 metrics at the 0.05 level, the fraction of sites at which the energy-conserving fluid is closer to the reference, and a composite score, the mean over the 12 metrics of the squared error in tolerance units.
The heat and temperature of the reference are given at full decay. The fluid heat over \SI{90}{\micro\second} is compared with this value, with the fluid heat to full decay as a secondary value. The partial-heat fluid counts heat by the window heat law of Appendix~\ref{app:transport}.

\subsection{Calibration and test protocol}\label{sec:protocol}
The sound speed, density and intrinsic absorption of each cell are those of the elastic reference, and the shear store has no fitted constant (\S\ref{sec:shearstore}). The two conversion terms of Eq.~\eqref{eq:model} depend on microstructure that the grid does not resolve, so each is scaled by one global constant per input type, $k_{xp}$ for the extinction and $k_{hp}$ for the pore heat. The constants were fitted to the elastic reference on \SI{24}{\micro\second} simulations of the 15 development sites and then fixed (Appendix~\ref{app:gr-test}). They are larger for clinical input, where the blurred scan no longer resolves the scattering of the pores.

The partial-heat and energy-conserving fluids share these constants. For the partial-heat fluid the spread $s_w$ of its window heat law, 0.6 for micro-CT and 0.5 for clinical input, was also fitted to the development temperatures (Appendix~\ref{app:transport}). The energy-conserving fluid has no window heat law. Its design choices, which are the masks, the store halo and the exponent of the clinical surface sharpening, were made on the development sites (Appendices~\ref{app:masks}, \ref{app:clinical} and~\ref{app:gr-ablation}). The raised-absorption fluid uses $k=3.85$, or \SI{13.1}{\decibel\per\centi\meter} in cortical bone, which matches the mean transmission of the reference on the development sites. Its comparison on the held-out sites was not pre-registered.

The energy-conserving fluid was fixed before any held-out site
was simulated with the store, and its test with micro-CT input, with the partial-heat fluid as comparator, was
registered before any test site was evaluated with the store. The sites had been used to test earlier forms of the base
medium, so they are held out for the store and the fitted constants. An amendment set the 12 metrics and tolerances of \S\ref{sec:obs} before any
comparison with the reference, after raw fluid outputs had been printed for 19 test sites (Appendix~\ref{app:gr-test}).
The pass rule required all 12 mean errors within tolerance at no fewer than 45 sites. On clinical input the micro-CT store rule was applied unchanged, and a test on the same 50 sites, evaluated per input, was registered before any test site was run with the store on clinical input. A further 30 sites were drawn after both tests, and no model was
fitted on them. Their test was registered for a porosity-resolved store (Appendix~\ref{app:porosity-stores}), with the
two fluids run unchanged. For the energy-conserving fluid they are additional sites and not a second held-out test.

\subsection{Geometric offsets between solvers}\label{sec:geometry}
The fluid solver places its sources and receivers one cell toward the grid origin along all three axes. The beam axes of the two solvers are then 0.36 to \SI{0.42}{\milli\meter} apart at the skull and their first source planes \SI{0.49}{\milli\meter} apart. Both solvers clamp their source planes for \SI{15.53}{\micro\second}, which makes them mirrors of opposite sign for the skull echo. The fluid inputs are also compressed laterally by 1.38\% (Appendix~\ref{app:maps}).
The reported errors are not corrected for these offsets, and Appendix~\ref{app:heldout} gives their effect. Only the depth profiles and maps of the fluids are placed on the medium cells after the one-cell offset is corrected.

\subsection{Aperture, therapy and imaging simulations}\label{sec:apps-setup}
The test beam is 4.8\,mm wide at the skull, whereas a therapeutic transducer insonifies several centimeters of it. We therefore superposed the single-beam heat of the 15 development sites over uniform footprints up to 50\,mm wide, as a hemispherical array would insonify \citep{clement2000hemisphere}, and over patterns of several foci. Elastic references under a 30\,mm planar source on curved slabs of real bone at va13, va01 and va11 test the superposition (Appendix~\ref{app:aperture}).

Therapy and imaging were simulated on micro-CT of the full skull. No elastic reference exists for these scenes, so they compare fluids. For therapy, a time-reversed focus 45\,mm below the inner table of a $64\times64$\,mm vertex cap was driven in each fluid through the window of \SI{15}{\milli\meter} radius that receives the most energy from the target in the partial-heat fluid.

For imaging, the 1024-element sparse matrix array of McCall et al.\ \citep{mccall2024development} was driven at 1.5\,MHz and placed 3.1\,mm from the outer table of the left temporal window. The absorption and the conversion of the fluids are scaled in proportion to frequency. Aberration was corrected with delays along straight rays through the sound-speed map of each run. A brain of speckle and wires was imaged with three compounded plane waves. Under plane waves the sidelobes of the sparse array fill anechoic regions with speckle even without the skull, so three anechoic cysts, 20, 20 and 25\,mm across at depths of 24, 38 and 59\,mm, were imaged with focused transmits at an F-number of 2 with the focus at 45\,mm, 49 lines 1\,mm apart and retrospective transmit beamforming. For passive cavitation mapping, three point emitters 11, 26 and 41\,mm below the inner table radiated a 1.5\,MHz pulse to the same array, and the signals were mapped by time-exposure acoustics \citep{norton2000time,gyongy2010passive} without skull correction.

The late backscatter at the held-out sites gives the error of each fluid in skull clutter. A beamformer with a sound speed of 1540\,m/s places the energy that returns at time $t$ after the skull echo at the depth $ct/2$ below the outer table, so the backscatter of each site is a profile of clutter against image depth. Rescaling the skull reverberation in each image region by the error of either fluid gives a band for the image of the reference. This band is indirect, because it transfers an error measured on vault sites at 1\,MHz to the temporal plate at 1.5\,MHz.

\section{Results}\label{sec:results}

\subsection{Conversion, storage, absorption and leakage}\label{sec:res-conversion}\label{sec:res-energy}\label{sec:res-naive}
The compressional wave converts to shear at normal incidence because the spacing of the trabeculae and pores is comparable to the 3.0\,mm compressional wavelength in bone at 1\,MHz (Fig.~\ref{fig:framework}b). In the three-dimensional field, 66\% of the strain energy and 67\% of the kinetic energy reside in the interface cells between bone and pore fluid, which make up 43\% of the bone (Appendix~\ref{app:reference}).
The conversion is fast. About 45\% of the incident energy at va01 is converted, and what remains in the bone after \SI{10}{\micro\second} is almost entirely shear. The shear share of the strain energy in the bone, from the divergence and curl of Eq.~\eqref{eq:wpws}, rises from 0.18 at \SI{2}{\micro\second} after the incident peak to 0.78 at \SI{4}{\micro\second} and first reaches 0.95 at \SI{10.1}{\micro\second} (Fig.~\ref{fig:framework}d). Apart from one dip when the source planes return the skull echo (Appendix~\ref{app:reference}), it then stays close to 0.95 to the end of the recording at \SI{83.9}{\micro\second}. Its mean of 0.953 is slightly above the equipartition value $16/17=0.941$ of Eq.~\eqref{eq:equip}. The shear share is low in the dense outer table and close to one in the diplo\"e (Appendix Fig.~\ref{fig:A-conversion}).

The converted energy stays in the bone and decays slowly (Fig.~\ref{fig:framework}c). For example, at va01 the energy in the skull
layer decays at \SI{0.12}{\decibel\per\micro\second} from 20 to \SI{60}{\micro\second}, a skull-layer lifetime of
\SI{35}{\micro\second}. Over the 65 vault sites with long references the lifetime of the energy in the box around the
bone has a median of \SI{36.9}{\micro\second} (28.9 to \SI{43.8}{\micro\second}). To first order this stored energy behaves as the diffuse reservoir of Eq.~\eqref{eq:reservoir}. At va01 the kinetic share of the box energy is 0.499 to 0.505, as the
virial theorem predicts, and the dissipated power per unit energy agrees with $\Gamma_a=2\alpha_0c_b\langle
f\rangle_K$ of Eq.~\eqref{eq:gammaa} to within 4\%. Over the 15 development sites $\Gamma_a$ is 0.021 to
\SI{0.029}{\per\micro\second} and leakage through the faces and sides accounts for 5.0 to 12.6\% of the decay rate. This $\Gamma_a$ corresponds to $\langle f\rangle_K=0.11$ to 0.16. The stored energy therefore resides mainly in sparse cells that contain both bone and pore fluid, where the absorption per unit energy is low. In solid bone the same absorption would give the reservoir a lifetime of \SI{5.4}{\micro\second}, so the lifetime depends on the properties given to these cells (\S\ref{sec:disc-scope}).

Most of the stored energy becomes heat. At the end of the recording, \SI{83.9}{\micro\second} after the incident peak,
the elastic reference has absorbed 0.526 of the incident energy $E_{\rm inc}$ and still stores 0.048, and it has transmitted
0.227, backscattered 0.158 and lost 0.048 through the sides (Fig.~\ref{fig:fluids}e). Of the energy stored at
\SI{17.9}{\micro\second}, 89.5\% is absorbed by the end of its decay. Because the absorption acts on all velocity components at
one rate, the late heat comes from the stored shear energy. The shear share of the cumulative heat rises from 0.45 at
\SI{10}{\micro\second} to 0.72 at \SI{83.9}{\micro\second}, and shear motion dissipates 96\% of the heat deposited after \SI{17.9}{\micro\second} (Figs.~\ref{fig:framework}c and~\ref{fig:fluids}e).
Over the full decay the reference deposits 1.31 to 2.31 times the heat of the \SI{24}{\micro\second} window at the 15
development sites, and its peak temperature rise after a \SI{10}{\second} exposure is 1.05 to 1.62 times the window
value. 

The heat and the late reverberation are two outputs of this stored energy, through its absorption and its leakage at the front and back faces. From 20 to \SI{60}{\micro\second} at va01 the late backscattered and transmitted energies decay at 0.17 and \SI{0.18}{\decibel\per\micro\second}, faster than the \SI{0.12}{\decibel\per\micro\second} of the stored energy (Fig.~\ref{fig:heatreverb}g). Most of this difference arises inside the box, because the energy near the tissue-facing surfaces, which is the energy that leaks, depletes faster than that of the inner diplo\"e. The leakage rate through the faces per unit stored energy falls by 29\% between 20--30 and 70--80\,\si{\micro\second}. Equation~\eqref{eq:reservoir} with constant rates therefore describes the stored energy and the heat but underestimates the decay of the late sound. Absorption removes the stored energy 9.2 to 10.1 times faster than leakage through the faces and sides of the box together, so about 90\% of it becomes heat and 10\% leaves the bone (marker 6 in Fig.~\ref{fig:framework}c). Over the 15 development sites this ratio is 7 to 19, and the leakage rate rises with $1/h^2$ ($r_s=0.88$), as expected for diffusion to the faces. We estimate that the energy that leaks through the inner table deposits only 0.1 to 0.2\% of the bone heat in the first 5\,mm of soft tissue, which is lossless in the simulations.

\subsection{Transmission, heat and reverberation of the fluid models}
\begin{figure}[!htbp]\centering
\includegraphics[width=\linewidth,height=0.74\textheight]{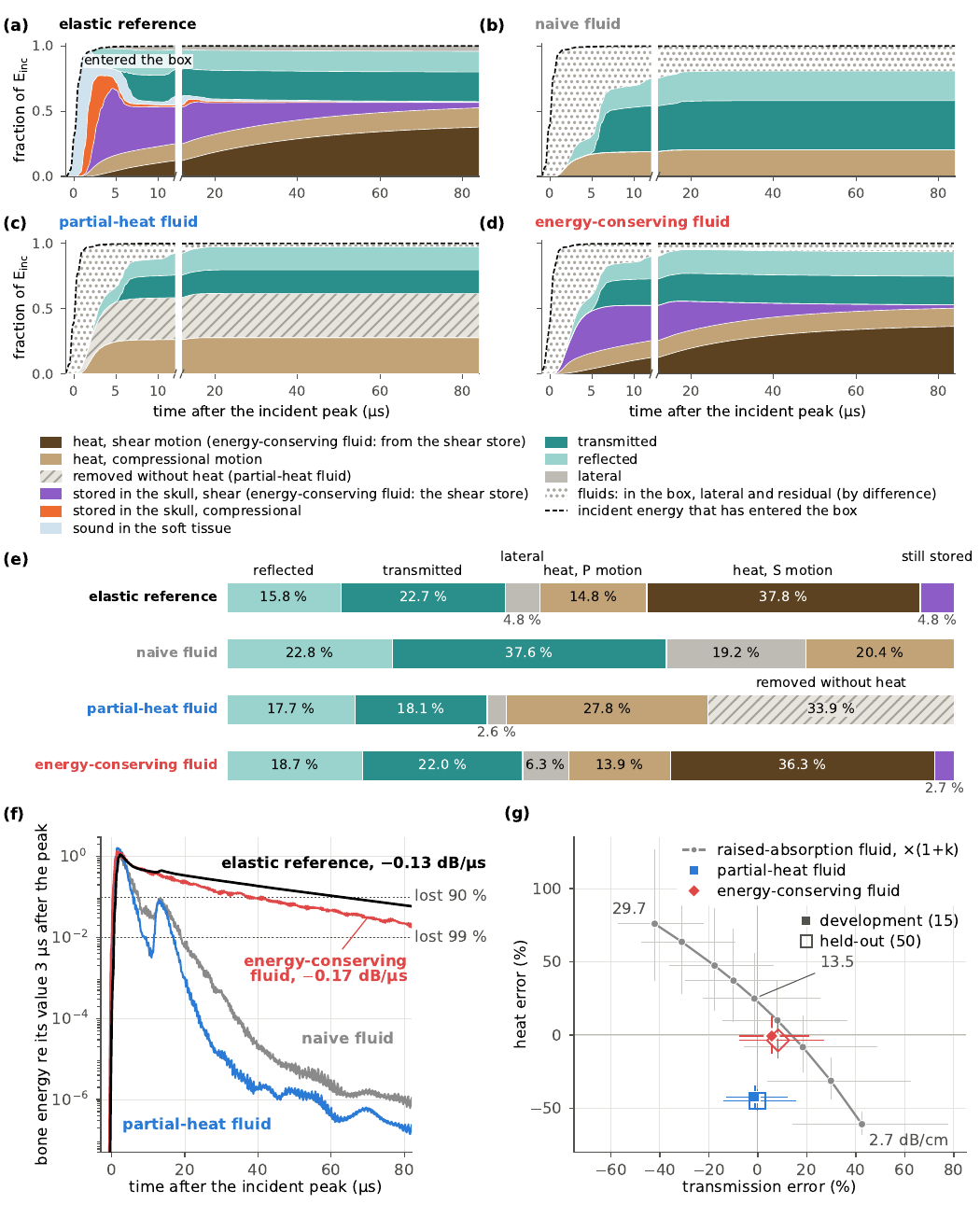}
\caption{(a) Elastic reference at va01 as in Fig.~\ref{fig:framework}c, (b) naive fluid, (c) partial-heat fluid
and (d) energy-conserving fluid on the same bands, stacked fractions of $E_{\rm inc}$ against time after the incident
peak of each run. Shear bands of the energy-conserving fluid, the shear store and its heat. Hatched, energy that the
partial-heat fluid removes without heating. For the fluids, box energy, lateral loss and estimator residual form one
band. (e) Balances at \SI{83.9}{\micro\second}, the end of the
\SI{90}{\micro\second} runs. (f) Bone energy relative to its value \SI{3}{\micro\second} after the incident peak, on
the beam-axis plane for the fluids, 90 and 99\% loss dotted.  (g) Heat error against transmission error, geometric site means with one site standard
deviation, heat against the full-decay heat of the elastic reference. Naive fluid with its cortical absorption raised by a factor $1+k$ (raised-absorption fluid, gray,
development sites, labels in dB/cm), partial-heat fluid (squares) and energy-conserving fluid (diamonds) on the
development (filled) and held-out sites (open).}
\label{fig:fluids}
\end{figure}

A fluid has no shear mode, so it must represent the energy that the bone converts to shear in another form. Figure~\ref{fig:fluids}a--e
follows the energy balance of the reference and of the naive, partial-heat and energy-conserving fluids at va01 to \SI{83.9}{\micro\second}. The naive fluid has the compressional physics of the reference and none of its shear. Over the
15 development sites it over-transmits the coherent beam by $+42.5\%$ (range $+1.6$ to $+118.7\%$), and its heat is
60.9\% below the full-decay reference. At va01 it absorbs only 0.204 of $E_{\rm inc}$ (Fig.~\ref{fig:fluids}b, e). By \SI{20}{\micro\second} the energy in its bone has fallen to 0.0079 of its value
\SI{3}{\micro\second} after the incident peak (Fig.~\ref{fig:fluids}f). By comparison, the energy in the bone on the beam plane
of the reference decays at \SI{0.13}{\decibel\per\micro\second}. A random density field can scatter the excess
transmission away, but it returns the energy as diffuse compressional sound and brings the transmitted coda up to 9.7\,dB above that of the reference at the four sites tested.

The partial-heat fluid removes the converted energy from the coherent wave by the extinction of Eq.~\eqref{eq:model}. It
counts part of the removed power as heat, on average 0.31 at the development sites, deposited within a fitted transport
length, and the rest is not retained in the simulation. With this extinction it reproduces the direct pass, and its insertion-loss
error on the development sites is $-1.2\%$ [$-7.9$, $+6.0$] in leave-one-out cross-validation. At va01 it removes 0.339 of $E_{\rm inc}$
without heating it and deposits 0.278 as heat, nearly all of it within the first \SI{10}{\micro\second}
(Fig.~\ref{fig:fluids}c, e). In its bone the energy decays at
\SI{0.62}{\decibel\per\micro\second} and has fallen by 57.6\,dB at \SI{40}{\micro\second} (Fig.~\ref{fig:fluids}f).

\label{sec:res-single}Neither fluid reproduces the transmission, the heat and the late reverberation together. A fluid that converts all of its absorption to heat cannot match the transmission and the heat independently, because one coefficient sets both (Fig.~\ref{fig:fluids}g). Over the 65 vault sites with micro-CT input, the reference loses $2.7\pm1.3$\,dB per centimeter of on-axis bone more than the naive fluid. Per site this loss follows the pore fluid crossed between the tables (Spearman $r_s=0.81$) more closely than the bone chord ($r_s=0.65$). The raised-absorption fluid matches the mean transmission of the reference, but its heat is then 23\% above the full-decay reference. The partial-heat fluid matches the transmission but produces no late reverberation (Fig.~\ref{fig:fluids}a, c, f), and a larger heat fraction would not change this. For the temperature alone a store is not strictly required. If the base medium deposits all of its converted power as heat, less the leaked share of the reference and with the fitted lateral spread of the window heat law, the mean error of the peak temperature rise at the development sites is $+19\%$. The shear store reduces this mean error to below 1\% without a fitted spread and also supplies the late reverberation.

\label{sec:res-shearstore}The energy-conserving fluid keeps the base medium of the partial-heat fluid and transfers the power that its extinction removes to the shear store of \S\ref{sec:shearstore}. The store absorbs this power as heat (Eq.~\eqref{eq:qstore}) or radiates it back as sound. At va01 the store holds 0.24 of $E_{\rm inc}$ \SI{17.9}{\micro\second} after the incident peak, compared with 0.29 in the box of the reference. On the beam plane the energy in its bone decays at \SI{0.17}{\decibel\per\micro\second} (Fig.~\ref{fig:fluids}f). By the end of the recording the fluid has deposited 0.503 of $E_{\rm inc}$ as heat and still stores 0.027, versus 0.526 and 0.048 in the reference (Fig.~\ref{fig:fluids}d, e). The store supplies 72\% of this heat, which matches the shear share of 0.72 in the cumulative heat of the reference. The transmitted and reflected fractions are within 0.03 of the reference. Over the development sites the heat error is $-0.7\%$, compared with $-42.6\%$ for the partial-heat fluid (Fig.~\ref{fig:fluids}g).

\subsection{Dependence on bone thickness}\label{sec:res-heatreverb}
\begin{figure}[!htbp]\centering
\includegraphics[width=\linewidth,height=0.72\textheight]{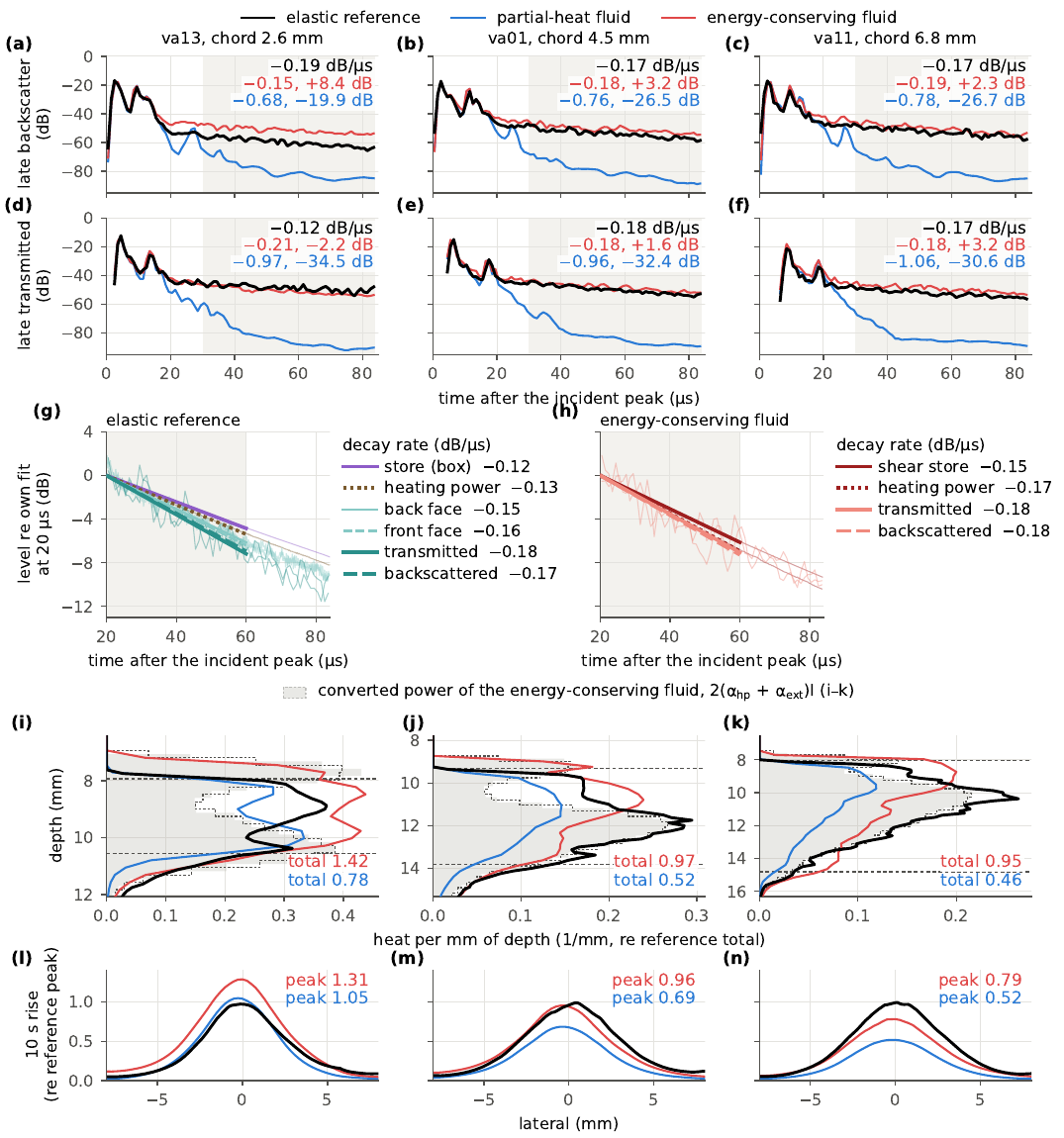}
\caption{(a--c) Backscattered $v_z^2$ (bone-free run subtracted) on the plane 2\,mm in front of the bone at va13, va01
and va11 (on-axis bone chord 2.6, 4.5 and 6.8\,mm), mean over $|y|\le8$\,mm in \SI{1}{\micro\second} bins, in dB re the
squared incident peak, late window (30 to \SI{84}{\micro\second}) shaded. (d--f) $|\mathbf v|^2$ on the monitor plane
1.5\,mm behind the bone, in dB re the squared focal peak of the bone-free run. Decay rates (dB/\si{\micro\second}, 20 to
\SI{60}{\micro\second}) and late-level errors printed. (g) Box energy, heating power, back- and front-face power and late
plane levels of the elastic reference and (h) shear-store energy, its heating power and late plane levels of the
energy-conserving fluid at va01, from \SI{20}{\micro\second} in dB re each curve's own 20 to \SI{60}{\micro\second} fit.
Thick lines, the fits. Thin lines, the recorded curves.
(i--k) Heat per millimeter of depth re the total heat of the elastic reference, bone surfaces on the beam axis dashed, with the power
$2(\alpha_{hp}+\alpha_{\rm ext})I$ converted by the base medium of the energy-conserving fluid in gray
(Fig.~\ref{fig:inputs}h, i). (l--n) Temperature rise after \SI{10}{\second} along the lateral axis at the hottest depth of
each model, re the reference peak. Fluid heat to full decay, on the medium cells (\S\ref{sec:geometry}).}
\label{fig:heatreverb}
\end{figure}

Leakage depends on the bone thickness (\S\ref{sec:reservoir}). In this section we use Fig.~\ref{fig:heatreverb} to compare both
measurements at three sites of increasing thickness, va13, va01 and va11, with on-axis bone chords of 2.6, 4.5 and
6.8\,mm. The partial-heat fluid has no stored energy to re-emit. Its late reverberation decays 3.6 to 8.1 times faster
than that of the reference and lies 19.9 to 34.5\,dB below it in the late window (Fig.~\ref{fig:heatreverb}a--f). At all three sites the
late backscatter of the energy-conserving fluid decays within \SI{0.04}{\decibel\per\micro\second} of the reference, and its late transmission within \SI{0.012}{\decibel\per\micro\second} at va01 and va11. However, its late
backscatter is 8.4, 3.2 and 2.3\,dB too strong. At va01 its shear store decays at \SI{0.15}{\decibel\per\micro\second}
from 20 to \SI{60}{\micro\second}, the heating power of the store at 0.17 and the late plane levels at
\SI{0.18}{\decibel\per\micro\second} (Fig.~\ref{fig:heatreverb}h). 

With both fluids taken to full decay, the energy-conserving fluid deposits 1.42, 0.97 and 0.95 of the reference heat at
the three sites, and its peak temperature rise after \SI{10}{\second} is 1.31, 0.96 and 0.79 of the reference
(Fig.~\ref{fig:heatreverb}i--n, Appendix Fig.~\ref{fig:A-heatmaps}). The partial-heat fluid reaches 0.52 of the reference
heat at va01 and 1.05, 0.69 and 0.52 of the peak temperature rise. The heat of the energy-conserving fluid is deposited closer to the bone surface than that of the reference. Over 33 sites, its total heat (laterally summed) peaks a median 0.77\,mm below the first bone cell, compared with 1.88\,mm for the reference.
The power that the base medium converts into the store, gray in Fig.~\ref{fig:heatreverb}i--k (maps in Fig.~\ref{fig:inputs}h, i), peaks a median 1.8\,mm below the first bone cell over the 15 development sites, at the same depth as the reference heat at these sites. However, the extinction envelope also covers the soft tissue above the outer table, where $f_a=0$ gives the full $k_{xp}$, and these cells convert 0.11 of the power. Because the store absorbs the power where it is converted, its heat peaks at or above the first bone cell at all 15 sites. It deposits 0.14 of this heat in the soft tissue above the bone, where the reference deposits none. Of the total heat of the fluid, a median 10\% (range 1 to 19\%) lies in the soft tissue next to the bone at the 50 held-out sites. This bias in depth therefore comes from the surface cells of the extinction envelope, where the store also has its largest damping, and not from a lack of transport. Appendix Fig.~\ref{fig:A-storyboard} extends the comparison to five sites at the 10th to 90th percentiles of the on-axis bone chord.

The heat errors of the energy-conserving fluid are largest in thin bone. Over the 15 development sites its full-decay peak temperature rise is 30.7\% and 45.4\% too high at the two thinnest sites, va13 and va03, and also 31.7\% too high at va00, with a chord of 6.6\,mm. Its late backscatter is too strong at all sites, by 1.5 to 8.4\,dB. At six sites with a mean bone thickness below 3\,mm, four of them held out, the base medium transfers to the store 1.37 times the conversion estimated for the reference, which is consistent with both errors. A change of the store affects both measurements. Doubling the damping of the store brings the late backscatter error over the development sites
to $+0.12$\,dB. It also raises the peak temperature error to $+13.6\%$ and moves the late transmitted error to
$-3.65$\,dB. Halving the damping moves the peak error to $-14.2\%$ (Table~\ref{tab:gr-ablation}). No single damping
corrects the heat and the late reverberation together.

\subsection{Validation on held-out sites}\label{sec:res-grtest}
\begin{figure}[!htbp]\centering
\includegraphics[width=\linewidth]{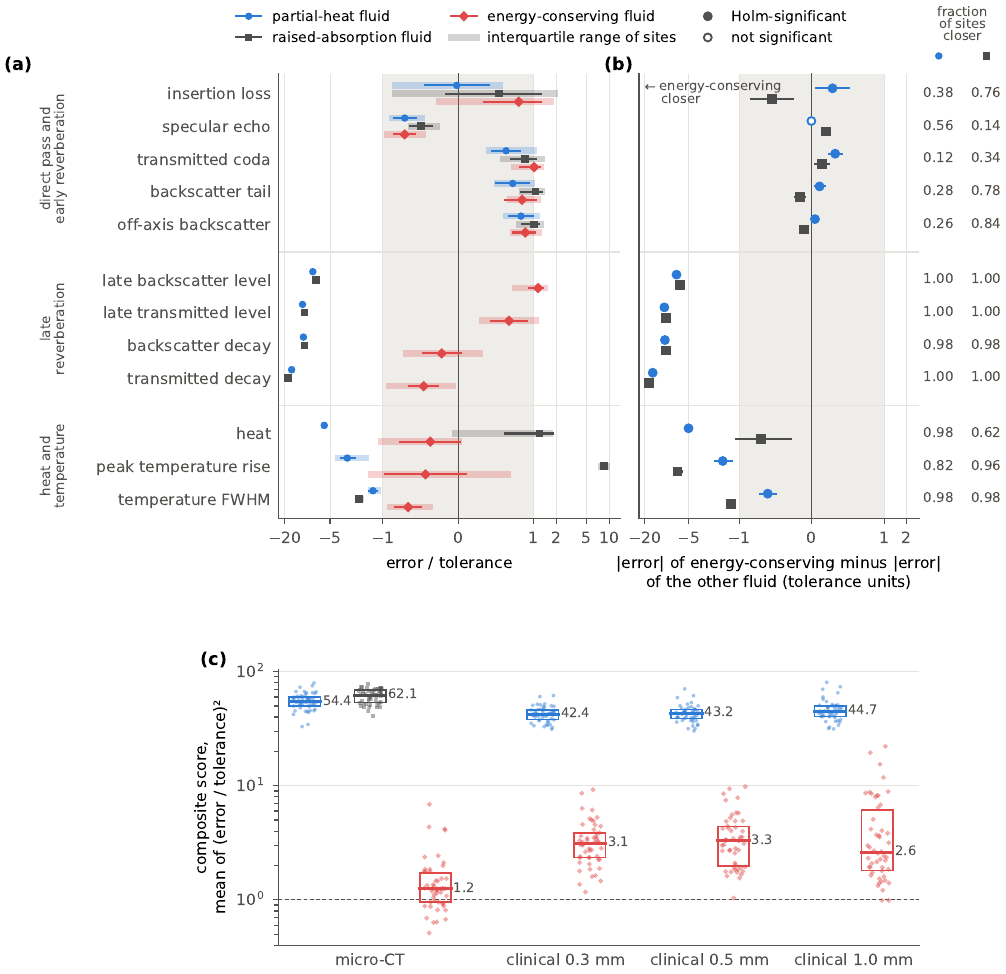}
\caption{(a) Mean error in tolerance units for the 12 metrics at the 50 held-out sites with
micro-CT input, with the 95\% $t$-interval (line) and the interquartile range of the sites (bar), for the partial-heat
fluid (blue), the naive fluid with its absorption raised by a factor $1+k$ (raised-absorption fluid, $k=3.85$, gray) and the
energy-conserving fluid (red). The shaded band marks one tolerance. (b) Paired difference per site of the absolute
error of the energy-conserving fluid minus that of the partial-heat fluid (blue) or of the raised-absorption
fluid (gray), in tolerance units, mean with 95\% $t$-interval. Negative values mean that the energy-conserving
fluid is closer to the reference. Filled markers mark differences significant in a Wilcoxon signed-rank test with Holm
correction over the 12 metrics at the 0.05 level. Right, fraction of sites at which it
is closer. Axes in (a) and (b) are linear within one tolerance and logarithmic beyond.
(c) Composite score per site, the mean over the 12 metrics of the squared error in tolerance units, for micro-CT and
clinical CT input at 0.3, 0.5 and 1.0\,mm, with boxes at the quartiles and medians printed, and a score of 1
dashed. The raised-absorption fluid was run on micro-CT only, and its comparison was not pre-registered.}
\label{fig:heldout-comparison}
\end{figure}

\begin{figure}[!htbp]\centering
\includegraphics[width=\linewidth]{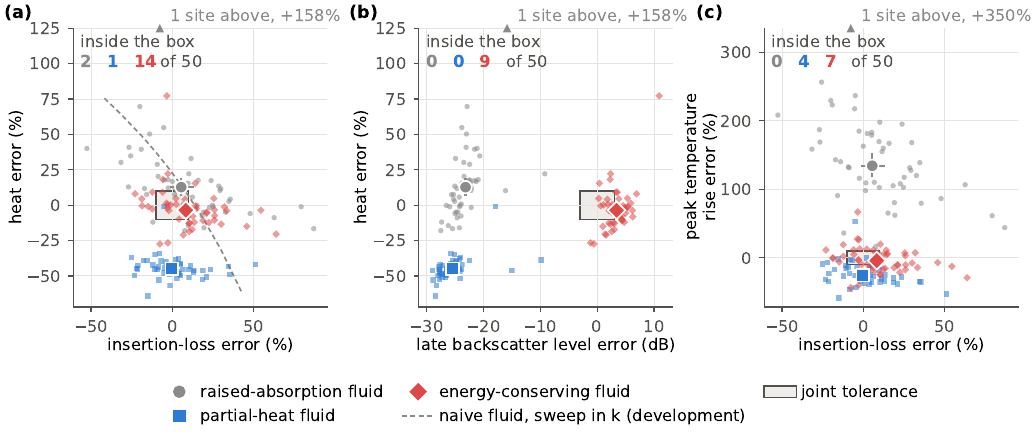}
\caption{(a) Insertion-loss error against heat error, (b) late backscatter level error against heat error and (c)
insertion-loss error against peak temperature rise error after \SI{10}{\second} at the 50 held-out sites with micro-CT
input, for the naive fluid with its absorption raised by a factor $1+k$ (raised-absorption fluid, $k=3.85$, gray), the partial-heat fluid (blue) and the
energy-conserving fluid (red). Small markers, sites. Large markers, means with 95\%
$t$-intervals. Box, joint tolerance, with the number of sites inside it per fluid. Dashed in (a), the development sweep
in $k$. One site of the raised-absorption fluid lies above the plotted range in each panel (caret, value printed). Errors are
against the \SI{90}{\micro\second} elastic reference, percent errors $100[\exp(\bar e)-1]$ of the mean log ratio
$\bar e$.}
\label{fig:validation}
\end{figure}

On the 50 held-out sites with micro-CT input the mean errors of the energy-conserving fluid lie within 1.14 tolerances for all 12 metrics and within tolerance for 10 of them (Table~\ref{tab:grtest}, Figs.~\ref{fig:heldout-comparison} and~\ref{fig:validation}). The pre-registered pass rule required all 12, so no fluid met it (Appendix~\ref{app:gr-test}). The partial-heat fluid is within tolerance for 5, and its mean errors reach 8.5 to 16.2 tolerances in the late reverberation and 6.0 in heat (Fig.~\ref{fig:heldout-comparison}a). In the paired comparison the energy-conserving fluid is closer to the reference than the partial-heat fluid on 7 of the 12 metrics, farther on 4 and not different on 1. It is closer than the raised-absorption fluid on 10 and farther on 2 (Fig.~\ref{fig:heldout-comparison}b). Its composite score has a median of 1.25 over the sites (interquartile range 0.95 to 1.71), versus 54.4 for the partial-heat fluid and 62.1 for the raised-absorption fluid, and it is lower than both at all 50 sites (Fig.~\ref{fig:heldout-comparison}c).

On the direct pass and the early reverberation the partial-heat fluid is closer to the reference, by less than half a tolerance. The absolute errors of the energy-conserving fluid are larger by 0.29 tolerances in insertion loss, 0.32 in the transmitted coda, 0.11 in the backscatter tail and 0.04 in the off-axis backscatter, and it is closer at 12 to 38\% of the sites. Its errors are smaller by 7.3 to 15.5 tolerances on the four late metrics, 5.0 on heat, 1.7 on the peak temperature rise and 0.6 on its FWHM. On these metrics it is closer at 82 to 100\% of the sites. The specular echo does not differ between the two fluids.

In transmission the shear store lowers the accuracy of the coherent beam, and the paired difference of the absolute insertion-loss errors, in units of 100 times the log ratio, is $+2.8$ [$+0.6$, $+5.1$] in favor of the partial-heat fluid (Fig.~\ref{fig:validation}a). In heat the 95\% intervals of the energy-conserving fluid lie within tolerance in all three metrics. The heat total includes the heat that the fluid deposits in the soft tissue next to the bone (\S\ref{sec:res-heatreverb}). Counting only the bone, the mean heat error is $-13.4\%$ instead of $-3.6\%$.
The late backscatter level of this fluid ($+3.41$\,dB) exceeds the \SI{3}{\decibel} tolerance (Fig.~\ref{fig:validation}b), as at the development sites ($+4.32$\,dB). Behind the bone the late-to-prompt energy ratio after \SI{30}{\micro\second} is on average 0.7\,dB above the reference in this fluid and 27.6\,dB below it in the partial-heat fluid.
The raised-absorption fluid, run on the held-out sites without refitting, keeps its matched transmission and deposits only 13\% too much heat, but it overestimates the peak temperature rise by 134.2\% (Fig.~\ref{fig:validation}c).
\label{sec:res-bias}The geometric offsets of \S\ref{sec:geometry} do not explain the late backscatter excess (Appendix~\ref{app:heldout}).
\label{sec:res-vd}On the 30 additional sites the mean errors of the energy-conserving fluid are within tolerance for 9 of the 12 metrics and those of the partial-heat fluid for 3.

\begin{table}[!htbp]\centering\small
\caption{Mean errors of the energy-conserving fluid / the partial-heat fluid at the 50 held-out vault sites against
the \SI{90}{\micro\second} elastic reference, with micro-CT ($\mu$CT) and clinical CT input. IL, heat, peak temperature rise
($\Delta T$) and its FWHM in percent, backscatter (bs) and transmitted (tx) levels in dB, decay rates in
dB/\si{\micro\second}. The scale of each metric is its pre-registered tolerance, which normalizes the errors in the composite score. Heat
over the \SI{90}{\micro\second} simulation (window heat law for the partial-heat fluid) against the full-decay reference.
The composite score is the median over sites of the mean over the 12 metrics of the squared error in tolerance units,
with the raised-absorption fluid ($k=3.85$, micro-CT only) as a third value. The last row gives the largest
per-site ratio of the two scores. The 95\% intervals and rms errors
of the micro-CT test are in Appendix Table~\ref{tab:grtest-ci}.}
\label{tab:grtest}\label{tab:clin}
\smallskip
\setlength{\tabcolsep}{4pt}
\begin{tabular}{lccccc}
\toprule
observable & scale & $\mu$CT & 0.3\,mm & 0.5\,mm & 1.0\,mm\\
\midrule
IL (\%) & 10 & $+8.3$/$-0.2$ & $+5.3$/$-6.3$ & $+12.0$/$-0.4$ & $+25.7$/$+13.3$\\
specular echo (dB) & 2 & $-1.42$/$-1.42$ & $-0.99$/$-0.80$ & $-1.64$/$-1.33$ & $-3.19$/$-2.70$\\
tx coda (dB) & 3 & $+3.03$/$+1.90$ & $+2.71$/$+0.33$ & $+2.19$/$-0.31$ & $+1.08$/$-1.51$\\
heat (\%) & 10 & $-3.6$/$-45.0$ & $-14.3$/$-43.6$ & $-10.8$/$-42.0$ & $-5.1$/$-44.7$\\
peak $\Delta T$ (\%) & 10 & $-4.3$/$-25.6$ & $-21.5$/$-23.3$ & $-22.8$/$-22.7$ & $-22.9$/$-28.7$\\
FWHM (\%) & 10 & $-6.4$/$-12.7$ & $-6.4$/$-14.1$ & $-6.5$/$-15.0$ & $-6.7$/$-14.3$\\
late bs (dB) & 3 & $+3.41$/$-25.39$ & $+6.41$/$-23.83$ & $+4.44$/$-23.47$ & $+2.21$/$-23.75$\\
late tx (dB) & 3 & $+2.02$/$-34.78$ & $+4.16$/$-34.97$ & $+3.85$/$-35.49$ & $+3.21$/$-36.04$\\
bs tail (dB) & 1.5 & $+1.27$/$+1.08$ & $+2.18$/$+2.10$ & $+1.80$/$+1.80$ & $+0.25$/$+0.25$\\
bs decay (dB/\si{\micro\second}) & 0.05 & $-0.01$/$-0.56$ & $+0.063$/$-0.40$ & $+0.052$/$-0.40$ & $+0.046$/$-0.41$\\
tx decay (dB/\si{\micro\second}) & 0.05 & $-0.02$/$-0.81$ & $+0.02$/$-0.67$ & $+0.02$/$-0.67$ & $+0.01$/$-0.68$\\
off-axis bs (dB) & 2 & $+1.77$/$+1.66$ & $+2.01$/$+1.91$ & $+1.43$/$+1.32$ & $+0.21$/$+0.08$\\
\midrule
composite score & & 1.25 / 54.4 / 62.1 & 3.12 / 42.4 & 3.30 / 43.2 & 2.60 / 44.7\\
largest per-site ratio & & 0.21 / 0.12 & 0.27 & 0.27 & 0.32\\
\bottomrule
\end{tabular}
\end{table}

\subsection{Clinical-resolution CT input}\label{sec:res-clinical}
Clinical CT resolves the cortical tables but not the trabeculae (Fig.~\ref{fig:inputs}, Appendix Fig.~\ref{fig:A-deconv}). On clinical-resolution CT computed from the micro-CT of the same 50 held-out sites at 0.3, 0.5 and 1.0\,mm the energy-conserving fluid still has the lower composite score at all sites for each voxel size (Fig.~\ref{fig:heldout-comparison}c). Its mean errors lie within tolerance for 5, 5 and 8 of the 12 metrics and those of the partial-heat fluid for 4, 4 and 3 (Table~\ref{tab:grtest}, Fig.~\ref{fig:clinical}). In the paired comparison it is closer to the reference on 7, 6 and 8 metrics, farther on 2, 1 and 2 and not different on the rest.

The store still recovers the late reverberation and most of the heat. The late levels of the energy-conserving fluid
are 2.2 to 6.4\,dB too strong, whereas those of the partial-heat fluid are 23 to 36\,dB too weak. Over the
\SI{90}{\micro\second} simulation the heat of the energy-conserving fluid is 5.1 to 14.3\% low, compared with 42.0 to 44.7\% for the partial-heat fluid.
However, the peak temperature rise of this fluid after
\SI{10}{\second} stays 21.5 to 22.9\% low at all three CT resolutions, about as low as for the partial-heat
fluid. This deficit arises in the clinical base medium. The sharpening of the two cortical surfaces, which sets the
clinical sound speed and density, removes about a third of the diplo\"e heat, and all processing steps together about
a quarter (Appendix~\ref{app:clinical-results}).

\subsection{Aperture size and multiple foci}\label{sec:res-aperture}
Because the stored energy moves laterally before it becomes heat, the heating error of a fluid depends on the insonified area. We compare the peak rises after superposition over footprints from 4.8 to 50\,mm wide (\S\ref{sec:apps-setup}). Relative to the reference, the peak
temperature rise after \SI{10}{\second} of the partial-heat fluid then falls from 0.75 to 0.58 and that of the
raised-absorption fluid from 3.18 to 2.00, while the energy-conserving fluid stays between 0.92 and 1.01. The elastic references with the 30\,mm source at va13, va01 and va11 give the same order of the predicted rises on the beam axis, with 1.31, 0.97 and 0.82 of the reference for the energy-conserving fluid, 0.76, 0.58 and 0.45 for the partial-heat fluid and 2.30, 1.55 and 0.98 for the raised-absorption fluid. The energy-conserving fluid is the closest at va13 and va01 and the raised-absorption fluid at va11. The real skull also adds hot spots off the axis that none of the fluids reproduces. In the volume peak, which includes these hot spots, the raised-absorption fluid is 17 to 66\% too high and the energy-conserving fluid 9 to 27\% too low, and the energy-conserving fluid is the closest only at va01 (Appendix~\ref{app:aperture}).

Neighboring foci add their stored heat in the same way. For a $3\times3$ grid of foci at 5\,mm pitch the peak rise grows 2.11 times over one focus in the reference and 1.70 times in the partial-heat fluid. For all simultaneous and sequential patterns the energy-conserving fluid stays within 16\% of the reference.

\subsection{Sensitivity to the elastic reference}\label{sec:res-sensitivity}
The storage time and the ranking of the fluids depend on the properties given to voxels that contain both bone and pore fluid. With the Hashin--Shtrikman variant of \S\ref{sec:sims}, shear still held 93\% of the strain energy in the bone at \SI{50}{\micro\second} at va01 and va11. However, the storage time fell from 36 and \SI{38}{\micro\second} to \SI{6}{\micro\second}, and the peak temperature rise of the reference increased by 43 and 55\%. Over 29 sites the late backscattered and transmitted levels of the reference fell by medians of 19 and 28\,dB. The energy-conserving fluid then overestimates them by 22 and 30\,dB, and the partial-heat fluid underestimates them by 7 and 6\,dB. With the heat terms left unchanged, the partial-heat fluid has the lower composite error at all 29 sites. With a similar reference on sharpened maps, halving the grid pitch lowered the late backscatter at va01 and va11 by a further 22 and 33\,dB, so the absolute level of the late reverberation is not converged.

On the volume-conserving map the reference stores about 5 times less energy at va01 and va11. Over four sites the energy-conserving fluid then overestimates the heat by 28\% and the late backscatter by 10\,dB and underestimates the transmission by 16\%.

\subsection{Full-skull thermal simulations}\label{sec:res-apps}
\begin{figure}[!htbp]\centering
\includegraphics[width=\linewidth]{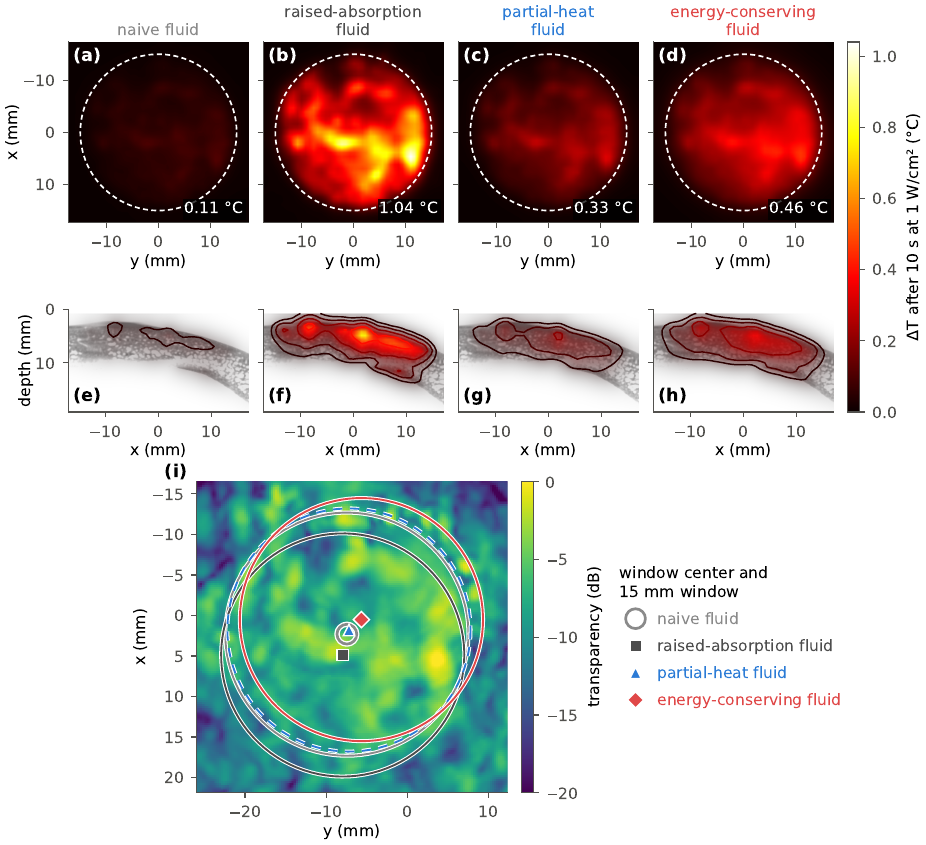}
\caption{(a--d) Depth maximum of the skull temperature rise after \SI{10}{\second} at
\SI{1}{\watt\per\centi\meter\squared} focal intensity on a $64\times64$\,mm micro-CT vertex cap, plan view under the
window of \SI{15}{\milli\meter} radius of the partial-heat fluid (dashed circle, coordinates from its center) that all time-reversed foci use, for
the naive fluid, the naive fluid with its absorption raised by a factor $1+k$ (raised-absorption fluid, $k=3.85$), the partial-heat fluid (window heat law) and the energy-conserving fluid, volume peak printed. (e--h) The same rise on the depth
section through the window center, drawn over the micro-CT bone fraction in light gray with an opacity that increases
with the rise and with contours at 0.05, 0.1, 0.2, 0.4 and \SI{0.8}{\celsius}, depth from the top of the crop, one
color scale for (a--h). (i) Energy reaching the outer skull surface from the brain target through the
energy-conserving fluid, in dB re the 98th percentile of the naive map, coordinates from the cap center, enlarged
around the best window of \SI{15}{\milli\meter} radius of each fluid (thin circle, dashed for the partial-heat fluid) with its center marked.}
\label{fig:apps}
\end{figure}

On the vertex cap the fluids share one window for the focus (\S\ref{sec:apps-setup}). The peak skull
temperature rise after \SI{10}{\second} is \SI{0.46}{\celsius} per \si{\watt\per\centi\meter\squared} of focal
intensity for the energy-conserving fluid, compared with 0.33 for the partial-heat fluid, 1.04 for the raised-absorption
fluid ($k=3.85$) and 0.11 for the naive fluid (Fig.~\ref{fig:apps}a--d). Depth
sections through the window center show the same rise in the bone (Fig.~\ref{fig:apps}e--h). The naive,
raised-absorption and partial-heat fluids choose windows within 3.17\,mm of each other, and the window of the
energy-conserving fluid lies 2.0\,mm from that of the partial-heat fluid (Fig.~\ref{fig:apps}i). The store thus changes
the predicted heating more than the choice of window.

\subsection{Transcranial imaging}\label{sec:res-imaging}
\begin{figure}[!htbp]\centering
\includegraphics[width=\linewidth]{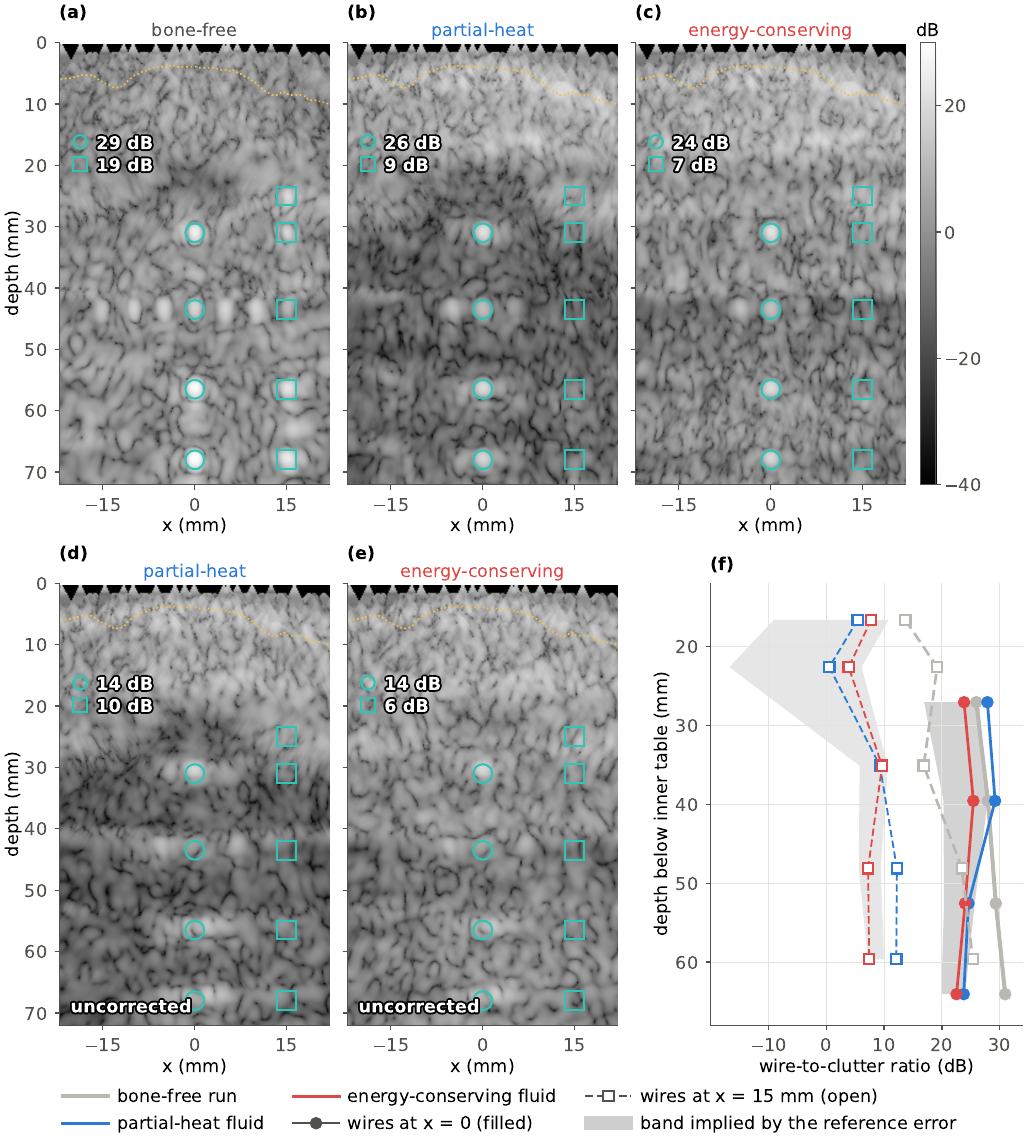}
\caption{(a--c) B-mode images through the left temporal window (1024-element sparse array, 1.5\,MHz, three plane
waves) of speckle and elevation wires after straight-ray aberration correction, for the bone-free run and the
partial-heat and energy-conserving fluids, and (d, e) the two fluids without the correction. Circles mark the wires at
$x=0$ and squares those at 15\,mm, which are plotted in (f), and the numbers give the median wire-to-clutter ratio of
each column. Each depth row is
divided by the median of the bone-free row, with the inner table dotted. (f) Wire-to-clutter ratio of the wire columns at
$x=0$ (filled) and 15\,mm (open) against depth below the inner table, gray band the level implied by rescaling the skull reverberation of the partial-heat
and energy-conserving fluids by their errors in Fig.~\ref{fig:imaging-clutter}e.}
\label{fig:imaging}
\end{figure}

The energy that the bone re-emits also returns to an imaging array as skull clutter. The fluids share the sound speed and density of the bone, so they produce the same aberration, which masks the difference between them (Fig.~\ref{fig:imaging}d, e). On point
targets 30\,mm below the inner table the aberration correction narrowed the point-spread function of the fluids from 2.81--3.05
to 1.95--1.99\,mm, compared with 1.78\,mm without the skull.

\begin{figure}[!htbp]\centering
\includegraphics[width=\linewidth]{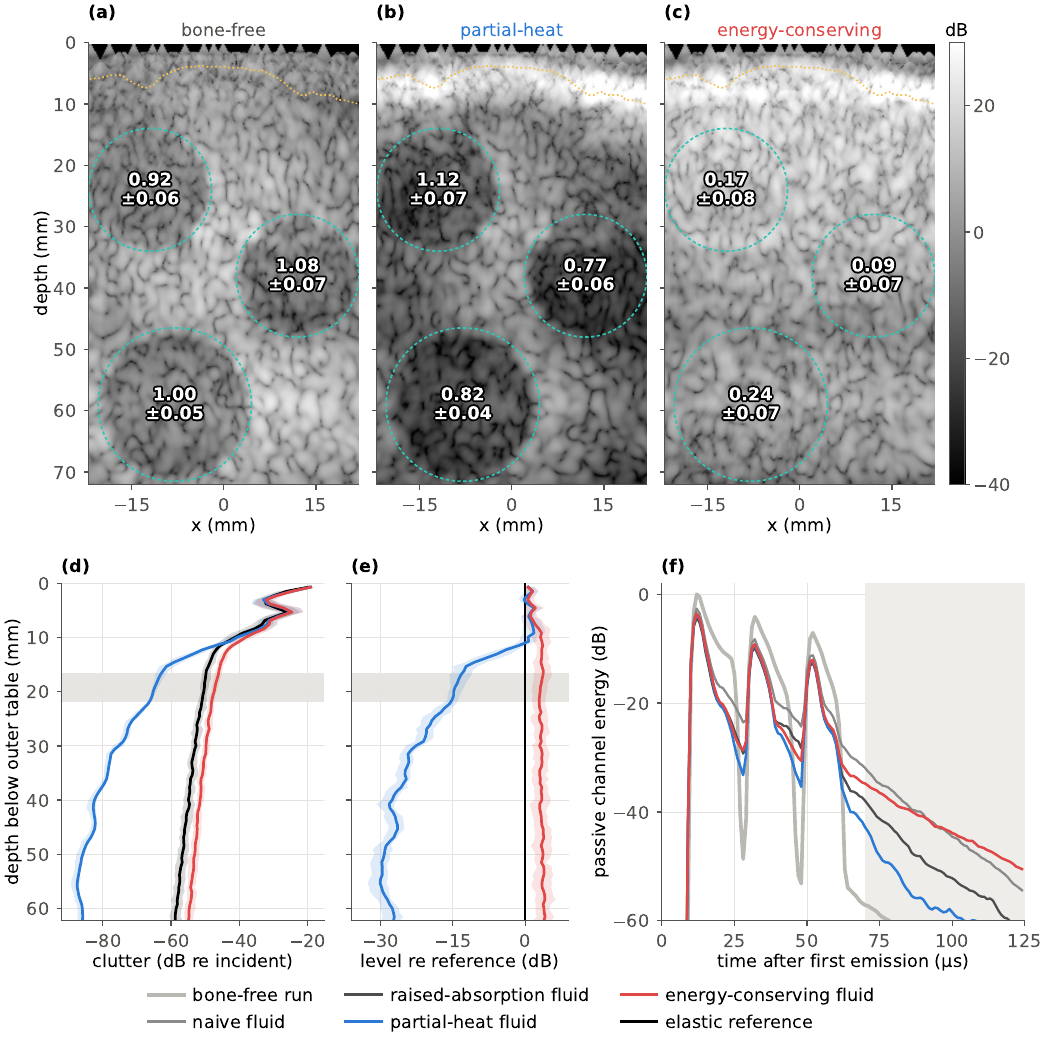}
\caption{(a--c) The media of Fig.~\ref{fig:imaging}a--c imaged with 49
focused transmits at F-number 2 with the focus at 45\,mm and lines every 1\,mm, retrospective transmit beamforming and
transmit and receive delays along straight rays through the sound-speed map, on a scene of three anechoic cysts. The
number in each cyst is its contrast-to-noise ratio and one standard deviation of a tile bootstrap. Each depth row is
divided by the median of the bone-free row, with the inner table dotted. (d) Skull clutter against equivalent depth
below the outer table ($c=1540$\,m/s) at the 50 held-out sites (1\,MHz, mean and 25 to 75\% band) and (e) its level
relative to the elastic reference, bone-free-run echo bins shaded. (f) Element-mean received energy of a passive scene of three
point emitters re the bone-free peak, late window shaded.}
\label{fig:imaging-clutter}
\end{figure}

The clutter estimated from the held-out sites (Fig.~\ref{fig:imaging-clutter}d) separates them. Relative to the elastic
reference the partial-heat fluid lies 1.6\,dB low between 5 and 15\,mm and 18.0, 26.4 and 29.0\,dB low between 15 and
30, 30 and 50, and 50 and 62\,mm. In the same bands the energy-conserving fluid lies 2.7, 3.3, 3.3 and 3.7\,dB high
(Fig.~\ref{fig:imaging-clutter}e), which is consistent with its late backscatter error in Table~\ref{tab:grtest}.

After the correction the median wire-to-clutter ratio of the wires on the array axis, 27 to 64\,mm below the inner table, was 26.2\,dB in the partial-heat fluid and 23.9\,dB in the energy-conserving fluid, compared with 28.7\,dB without the skull (Fig.~\ref{fig:imaging}a--c). Without the correction it fell to 14.4 and 14.2\,dB (Fig.~\ref{fig:imaging}d, e). For these bright targets on the array axis the aberration thus reduces the ratio by 10 to 12\,dB and the choice of fluid changes it by about 2\,dB. In the column at $x=15$\,mm the ratios are lower, the correction changes them by only about 1\,dB and the order of the fluids after the correction is the same. Because it omits the reverberation that the shear store re-emits, the partial-heat fluid overestimates the wire-to-clutter ratio. It lay above the band of the reference at 8 of the 14 wires, by 1.3 to 5.7\,dB, whereas the energy-conserving fluid lay inside the band at 13 (Fig.~\ref{fig:imaging}f).

In the anechoic cysts the image level is set by the clutter (Fig.~\ref{fig:imaging-clutter}a--c). Without the skull the cysts reached a
contrast-to-noise ratio of 0.92 to 1.08, compared with 1.91 for an ideal anechoic cyst in speckle. Through the temporal plate
the partial-heat fluid gave 0.77 to 1.12, close to the bone-free image. However, the energy-conserving fluid filled the cysts
with the reverberation of the bone. Their contrast rose from $-19.1$ to $-13.9$\,dB without the skull to $-4.3$ to
$+0.2$\,dB, and their contrast-to-noise ratio fell to 0.09 to 0.24.

With transmit delays for a sound speed of 1540\,m/s the skull widened the focus on the axis from 3.8 to 7.2\,mm. The contrast-to-noise ratio was then 0.64 to 1.11 in the partial-heat fluid and 0.03 to 0.27 in the energy-conserving fluid. A better focus does not remove the clutter of the energy-conserving fluid, because this clutter is the stored energy that the bone re-emits after the pulse has passed. At 35 vault sites at 1.5\,MHz the late backscatter of the energy-conserving fluid is 4.2\,dB above the elastic reference and that of the partial-heat fluid 22.4\,dB below it, or 3.2 and 26.4\,dB if the absorption does not depend on frequency.

In passive cavitation mapping the path is reversed. The shared aberration sets the whole-record maps, in which the emitters lie 15.6 to
18.3\,dB below their bone-free level in each fluid. However, the store changes the coda
that follows each emission. Mapped after \SI{70}{\micro\second}, when the direct arrivals have ended, this late signal
is 12.2\,dB brighter with the store than with the partial-heat fluid. Its energy lies
27.4\,dB below the total with the store and 38.9\,dB with the partial-heat fluid, compared with 55.1\,dB without the skull (Fig.~\ref{fig:imaging-clutter}f).

\section{Discussion}\label{sec:discussion}
Of the fluids tested, only the one that keeps the energy that the trabeculae convert to shear reproduced both the mean transmission and the mean skull heating of the vault on the held-out micro-CT sites, with mean errors of $+8.3\%$ in insertion loss and $-3.6\%$ in heat. The partial-heat fluid reproduced the insertion loss ($-0.2\%$) but not the heat ($-45.0\%$). At individual sites the errors are larger. Their rms is 17.7\% in insertion loss and 14.3\% in heat, and both errors were below 10\% at 14 of the 50 sites. Its composite error was lower than those of the partial-heat and raised-absorption fluids at all 50 sites (\S\ref{sec:res-grtest}). On micro-CT the shear physics that a fluid omits can thus be replaced by one diffuse store driven by the conversion of the base medium. However, the microstructure that clinical CT loses cannot be replaced in the same way, so the clinical results test the input as much as the fluid.

\subsection{Storage of converted energy, heat and reverberation}\label{sec:disc-transport}\label{sec:disc-fluid}\label{sec:disc-store}
In the elastic reference multiple scattering keeps the converted energy in the bone close
to elastic equipartition \citep{weaver1982diffuse,hennino2001observation} for tens of microseconds, and absorption removes most of it
(\S\ref{sec:res-energy}). The heat used in therapy and the late
reverberation seen in imaging are therefore two outputs of the same stored energy. This agrees with the full-elastic
decomposition in which absorption is a small part of the skull attenuation near 1\,MHz
\citep{pinton2012attenuation}, because the energy removed from the coherent wave is absorbed later in the bone. Coupled elastic and thermal simulations of bone found shear heating at oblique incidence and similar temperature rises in fluid and elastic models near normal incidence \citep{treeby2015contribution}. With the trabeculae resolved, shear also dominates the heating at normal incidence, mostly in the diplo\"e (\S\ref{sec:res-energy}), which agrees with the location of the skull lesions reported after transcranial thermal treatments \citep{mcdannold2020predicting}.

Both outputs are proportional to one stored energy, but they constrain it differently. Leakage takes only 5 to 13\% of the energy, so the heat depends mainly on the converted energy, whereas the late sound depends on both the leakage and the absorption (Table~\ref{tab:gr-ablation}). The energy-conserving fluid represents the
rate at which the trabeculae remove energy from the compressional field, the storage of that energy and its absorption
over its lifetime. Because the store is a scalar field, it cannot represent the direction or polarization of the
shear motion, and it has no guided plate waves. The late backscatter of the energy-conserving fluid is 3.4\,dB and its transmitted coda 3.0\,dB above the reference. The late backscatter excess is energy returned from the store, whereas 1.90 of the 3.03\,dB excess of the transmitted coda is already present in the partial-heat fluid, which has no store. The base medium transfers more power to the store than the elastic conversion, most of all in thin plates (\S\ref{sec:res-heatreverb}). Stores that follow the
local pore fraction remove most of this excess but narrow the heat (Appendix~\ref{app:porosity-stores}), which is
consistent with an excess in the input of the store.

\subsection{Implications for treatment planning and imaging}\label{sec:disc-planning}\label{sec:disc-clinical}
Compressional-wave solvers differ in focal pressure by a median below 10\% \citep{aubry2022benchmark}, and omitting
shear raises the focal pressure by about a third \citep{jiang2020numerical}. A raised absorption corrects the amplitude
of homogenized skull maps only in part \citep{robertson2018homogenisation}, and our results show that matching the
transmission does not correct the heat either. The raised-absorption fluid concentrates the heat in the cortical tables under the beam, because its absorption follows the bone fraction, whereas the bone spreads the converted energy laterally before absorbing it. This fluid therefore over-predicts the peak skull temperature (\S\ref{sec:res-grtest}). For example, on a full skull cap the energy-conserving fluid predicts 1.4 times the peak rise of the
partial-heat fluid and 0.44 times that of the raised-absorption fluid (\S\ref{sec:res-apps}).

The lateral transport of the stored energy also makes the heating error of a fluid depend on the treatment geometry, because the late heat spreads beyond the beam and adds to the heat of a wide footprint. The heat law of the partial-heat fluid fixes the share and the spread of the heat for one beam 4.8\,mm wide over \SI{24}{\micro\second}. The tests on the vault sites use that beam and therefore overstate the accuracy of this fluid for a general transducer. Its peak rise relative to the reference falls as the footprint widens (\S\ref{sec:res-aperture}), so a plan would need a new calibration for each aperture, focal pattern and exposure. The constants of the energy-conserving fluid are local rates of conversion and absorption that do not refer to the beam. The same store therefore applies to multiple foci, whose stored heat adds (\S\ref{sec:res-aperture}).

The stored energy that leaks through the inner table reaches the brain after the direct pass. Its heat in the adjacent tissue is at most an estimated 0.2\% of the bone heat, but it forms the late reverberation next to the skull. The same energy returns to the array as the deep skull clutter of B-mode images and the coda of passive cavitation maps, and the partial-heat fluid removes both (\S\ref{sec:res-imaging}). In sustained cavitation the coda of each emission overlaps the following ones, so this fluid underestimates the background. The loss of image quality from reverberation depends on the brightness of the target, unlike the loss from aberration \citep{soulioti2025quantification}. The echo of a bright wire exceeds the reverberation of either fluid, whereas the level of an anechoic cyst is below it, so its visibility depends on the stored energy that only the energy-conserving fluid keeps. If the late backscatter errors at the vault sites also hold for the temporal plate, the cysts of the reference lie between the images of the two fluids. These images come from one skull geometry and one speckle realization. In thin skull regions Soulioti et al.\ \citep{soulioti2025quantification} found little effect of the microstructure on the overall reverberation. The clutter that the store adds through the temporal plate therefore needs a test against an elastic reference or a measurement.

On clinical CT the shear store restores the late reverberation and most of the heat, but the peak temperature rise stays about a
fifth low at all three voxel sizes (\S\ref{sec:res-clinical}). The deficit comes from the clinical base medium, which
keeps 0.71 of the compressional intensity of the diplo\"e at 0.5\,mm. The surface sharpening that sets the
impedance of the tables removes about a third of the diploic heat of the reference. A clinical fluid needs a base medium that restores the impedance of the tables without lowering the intensity in the diplo\"e. Even with the present base medium the energy-conserving fluid is the more accurate choice on clinical CT. Its heat is 5 to 14\% too low, compared with 42 to 45\% for the partial-heat fluid, and its composite error is lower at all sites (Table~\ref{tab:clin}). The peak temperature rises of the two fluids are similarly low at 0.3 and 0.5\,mm.

\subsection{Limitations}\label{sec:disc-scope}
All 101 slabs come from one skull, so the tests measure transfer across the vault of one specimen and not across subjects or ages. The Hounsfield-unit ramp keeps only part of the bone volume of this dry specimen (\S\ref{sec:sims}). On a volume-conserving map the energy-conserving fluid overestimates the heat (\S\ref{sec:res-sensitivity}), so patient CT needs a calibrated map and a refit of the base medium. The store was not tested at oblique incidence or on single plates such as the temporal squama, which support guided plate waves \citep{viktorov1967rayleigh,kilinc2025figure,sugino2021experimental} and through which the images of \S\ref{sec:res-imaging} were computed. The drive is narrowband at 1\,MHz, and at 1.5\,MHz we report only the late backscatter. The heat of the energy-conserving fluid is deposited too close to the bone surface, and a median 10\% of it is in the soft tissue next to the bone (\S\ref{sec:res-heatreverb}). Heat diffuses over 2.3\,mm in the 10\,s exposure and the mean error of the peak rise is $-4.3\%$, but the bias would affect short exposures more. Inside the bone the extinction envelope leaves out the center of large pores, so very open trabecular bone is over-transmitted. The clinical-resolution CT is computed from the micro-CT, is noise-free and omits beam hardening and the dependence of Hounsfield units on photon energy and reconstruction kernel \citep{webb2018measurements}, and the elastic physics on clinical CT was not simulated.

No measurement of the late reverberation or of the storage time of skull bone was available to test the reference. The reference models bone as a solid with the properties of Pinton et al.\ \citep{pinton2012attenuation}, and voxels that contain both bone and pore fluid take intermediate properties. The storage time, the level of the late reverberation and the ranking of the fluids depend on this choice. With the alternative properties of \S\ref{sec:res-sensitivity} the reference stores the energy for \SI{6}{\micro\second}, and the partial-heat fluid has the lower composite error. Measurements of shear attenuation in trabecular bone are needed to choose between these models.
Finally, the reference neglects the viscous pore-fluid coupling of Biot theory
\citep{biot1956theory,biot1956higher,hosokawa1997ultrasonic,haiat2008fastwave} and damps shear at the compressional rate, although
the shear attenuation of skull bone differs \citep{white2006longitudinal,pichardo2017viscoelastic}. Finite-difference
simulations on micro-CT of trabecular bone without absorption underestimate its measured attenuation
\citep{bossy2007three}, so the stored energy also depends on the absorption of the reference, which was measured for
cortical bone only \citep{pinton2012attenuation}.

\section{Conclusion}\label{sec:conclusion}
Bone is a solid. In our elastic simulations of the cranial vault at 1\,MHz the trabeculae of the diplo\"e convert the compressional wave to shear
even at normal incidence. Multiple scattering keeps the converted energy in the bone, where absorption turns most of it
into heat over tens of microseconds and the rest is re-emitted as late reverberation. Skull heating and skull clutter are
therefore two outputs of the same stored energy.

Existing fluid models of bone do not store this energy. Raising the absorption to match the transmission overestimated the peak temperature rise by 134\% on 50 held-out vault sites, and turning only part of the converted power into heat underestimated the deposited heat by 45\% and the peak rise by 26\%. The energy-conserving fluid reduces these mean errors to $-3.6\%$ in heat and $-4.3\%$ in peak temperature rise, which substantially improves the estimate of thermal deposition in bone. Counting only the heat inside the bone, the mean heat error is $-13\%$. The mean insertion-loss error is $+8.3\%$, compared with $-0.2\%$ for the partial-heat fluid. The energy-conserving fluid also reduces the absolute errors of the late backscattered and transmitted levels by 22 and 32\,dB on average compared with the partial-heat fluid, and its composite error was lower at all 50 sites.

This improvement follows from the physics of the bone. The shear store represents the conversion by the trabeculae, the storage by multiple scattering, and the decay by absorption and leakage. Its coupling and decay follow from the elastic reference, with no additional fitted constant. Because they are local rates that do not refer to the beam, the same store applies to wide beams and multiple foci, for which a fixed heat fraction would need a new calibration. The same store also supplies the late reverberation that forms the deep clutter in transcranial images.

The advantage extends to clinical-resolution CT, where the mean heat error was $-5$ to $-14\%$ compared with $-42$ to $-45\%$ for the partial-heat fluid, and the composite error was lower at all sites for all three voxel sizes. The peak temperature rise was 21 to 23\% low because the clinical base medium underestimates the intensity in the diplo\"e, so a clinical base medium that preserves this intensity would improve this estimate. Measurements of the shear attenuation of trabecular bone would set the storage time, on which the late reverberation and the heat depend. A single energy-conserving shear store thus gives the fast fluid solvers used in treatment planning and imaging a physical model of both skull heating and late reverberation.

\section*{Data and code availability}
The fluid simulations are based on fullwave2-ultra \citep{pinton2026fw2ultra}, available at
\url{https://github.com/pinton-lab/fullwave2-ultra}. The shear store is an extension that is not yet in the public release. The skull geometry is the public Halle micro-CT
\citep{kirchner2022halle}.

\section*{Ethics}
This study used only a public micro-CT data set of an ex vivo skull from a consenting body donor
\citep{kirchner2022halle}.

\clearpage
\begin{appendices}
\setcounter{figure}{0}\setcounter{table}{0}
\renewcommand{\thefigure}{A\arabic{figure}}\renewcommand{\thetable}{A\arabic{table}}
\renewcommand{\theHfigure}{A\arabic{figure}}\renewcommand{\theHtable}{A\arabic{table}}
\renewcommand{\topfraction}{0.9}\renewcommand{\bottomfraction}{0.8}\renewcommand{\textfraction}{0.08}\renewcommand{\floatpagefraction}{0.8}
\section{Elastic reference simulations}\label{app:reference}
The elastic reference is a three-dimensional velocity--stress finite-difference solver for Eq.~\eqref{eq:elastic}
\citep{pinton2012attenuation}. It resolves the compressional wave, both shear polarizations and their conversion at
each interface at the native \SI{125}{\micro\meter} resolution of the slab, which is surrounded by soft tissue. The
base medium was fitted on \SI{24}{\micro\second} runs without an absorbing layer, and the \SI{90}{\micro\second}
references of \S\ref{sec:sims} add an 8\,mm absorbing layer on all six faces. At the development sites the two agree
over \SI{24}{\micro\second} to within 0.11\% in insertion loss and 0.03\,dB in the backscatter metrics and the specular
echo. Of the calibration metrics only the transmitted coda differs (mean 1.8\,dB), because the faces of the smaller
domain raise it. The clamped source plane (\S\ref{sec:geometry}) re-reflects the specular echo and returns 4.8\% of
$E_{\rm inc}$ toward the bone through the backscatter plane 9 to \SI{14}{\micro\second} after the incident peak, which
gives the dip of the backscattered energy in Fig.~\ref{fig:framework}c.

\begin{figure}[!htbp]\centering
\includegraphics[width=\linewidth]{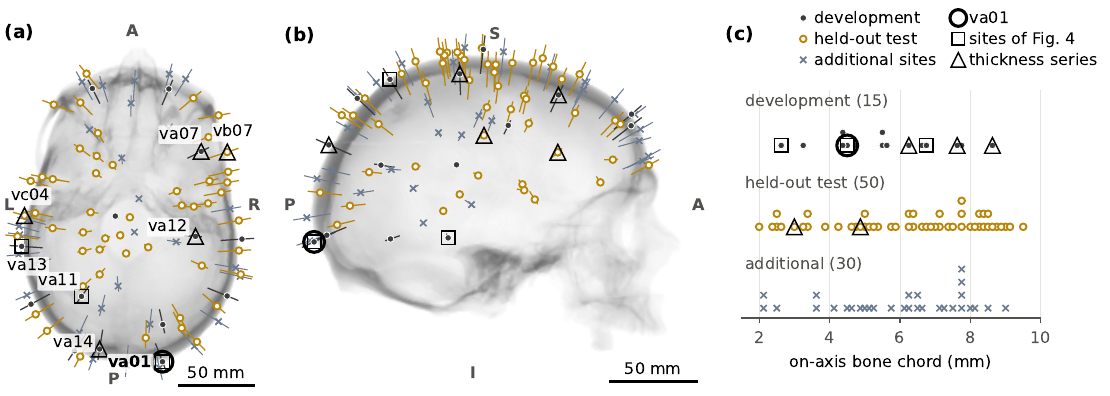}
\caption{(a) Top view, anterior (A) up and left (L) on the left, and (b) lateral view, anterior right and
superior (S) up, of the bone projection of the skull CT with 50\,mm scale bars and the beam entry point and beam line of
each site. Filled dark gray dots, the 15 development sites (va). Open gold circles, the 50 held-out sites (25
vb, 25 vc). Slate crosses, the 30 additional sites (vd). Bold ring, va01. Squares, va13, va01 and va11 of
Fig.~\ref{fig:heatreverb}. Triangles, the five sites of Fig.~\ref{fig:A-storyboard}. (c) On-axis bone chord of each
site, 2.6 to 8.6\,mm (development), 2.0 to 9.5\,mm (held-out) and 2.1 to
9.0\,mm (additional).}
\label{fig:sites}
\end{figure}

\begin{figure}[!htbp]\centering
\includegraphics[width=\linewidth]{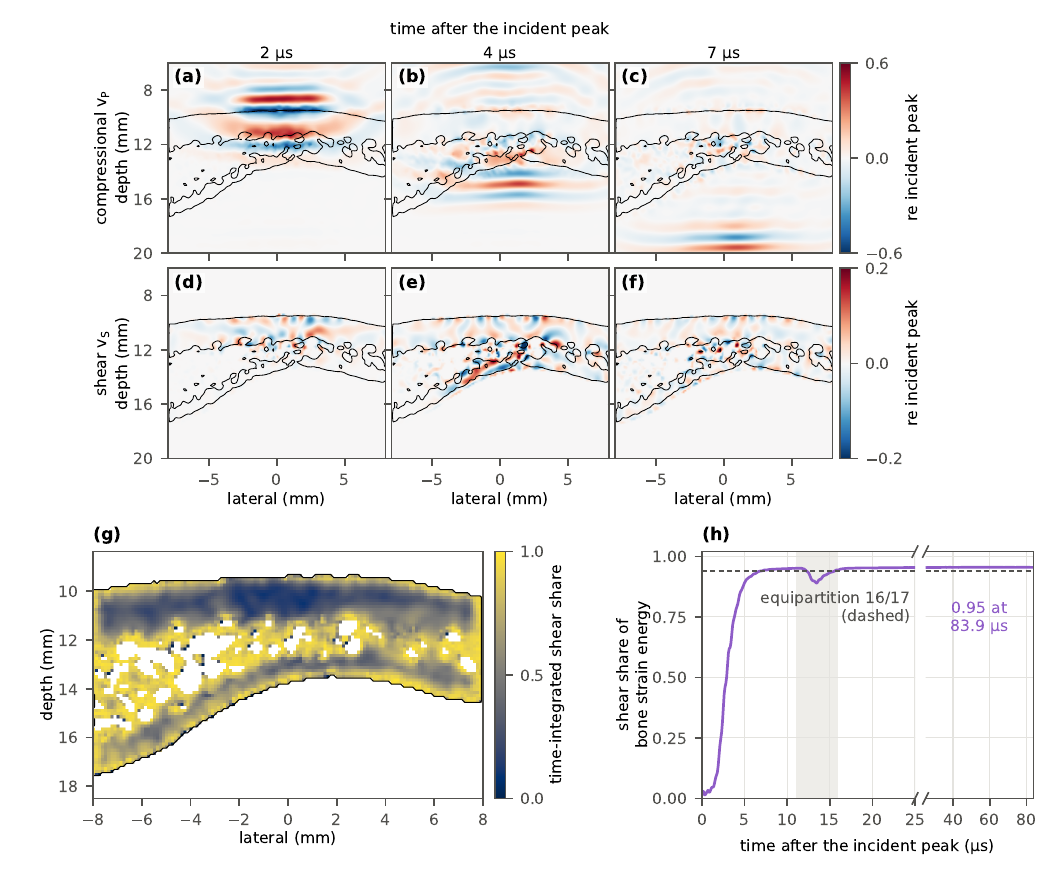}
\caption{(a--c) Compressional part $v_P$ and (d--f) shear part $v_S$ of the particle velocity in the elastic reference
at va01 on the plane through the beam axis, 2, 4 and \SI{7}{\micro\second} after the incident peak, relative to the
incident peak, with the bone outline at $f=0.5$. (g) Time-integrated shear share of the strain energy,
$\int W_S/\int(W_P+W_S)$, on the same plane over \SI{24}{\micro\second}, inside the bone envelope (black line), with pores
white. (h) Shear share of all bone cells (Eq.~\eqref{eq:wpws}) against time after the incident peak, with the
equipartition value 16/17 dashed and the value at \SI{83.9}{\micro\second} printed. The time axis is compressed after
\SI{25}{\micro\second}, and the shading marks the return of the clamped source planes into the bone, 11 to
\SI{16}{\micro\second}.}
\label{fig:A-conversion}
\end{figure}

Figure~\ref{fig:A-conversion} shows the mode conversion at va01. The one dip of the shear share in (h), to 0.89 at
\SI{13.4}{\micro\second}, falls in the window in which the clamped source planes return the skull echo. With a looser
or a stricter interface threshold the interface cells between bone and pore fluid make up 57 or 32\% of the bone and
contain 77 or 52\% of the strain energy.

Over depth the heat of the shear store follows the power converted by the base medium with a median Pearson correlation of 0.77 at the 15 development sites. The centroid of the reference heat lies only 0.33\,mm deeper than that of the converted power.

\begin{figure}[!htbp]\centering
\includegraphics[width=\linewidth]{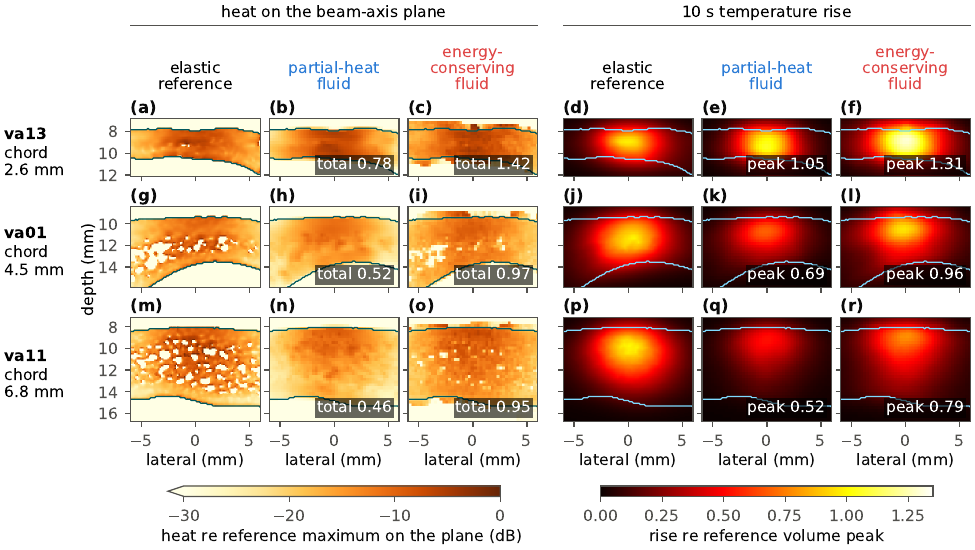}
\caption{(a--r) Heat and 10\,s temperature rise on the velocity plane of the elastic reference through the beam axis at va13 (a--f),
va01 (g--l) and va11 (m--r), with the on-axis bone chord of each site. The first three columns give the heat and the
last three the 10\,s rise of the elastic reference (black), the partial-heat fluid (blue) and the
energy-conserving fluid (red). Lateral position and depth share one scale, $\pm6$\,mm laterally and from 1\,mm above
the bone envelope (dark teal line on the heat maps, cyan on the rises) to 1.5\,mm below its lower surface within 2\,mm of the axis. Fluid maps are on the
\SI{257}{\micro\metre} grid, corrected for the one-cell offset of \S\ref{sec:geometry}. Heat in dB re the maximum
of the elastic reference on the plane, white below $-30$\,dB, and rises relative to the volume peak of the elastic reference, linear from 0 (black) to 1.35. Each
fluid's heat total (b, c, h, i, n, o, labeled total) and volume peak rise (e, f, k, l, q, r, labeled peak) relative to the reference are printed.
In (c, i, o) heat extends beyond the bone outline because the shear store reaches two cells (0.5\,mm) into the soft tissue and is damped there (Appendix~\ref{app:goldenrule}). The heat of the elastic reference and of the energy-conserving fluid is taken to full decay, and the partial-heat fluid uses its window heat
law.}
\label{fig:A-heatmaps}
\end{figure}

Figure~\ref{fig:A-heatmaps} shows the heat and the 10\,s temperature rise on the beam-axis plane at the three sites
of \S\ref{sec:res-heatreverb}, with the temperature computation of Appendix~\ref{app:scoring}.

\begin{figure}[!ht]
\centering
\includegraphics[width=\linewidth]{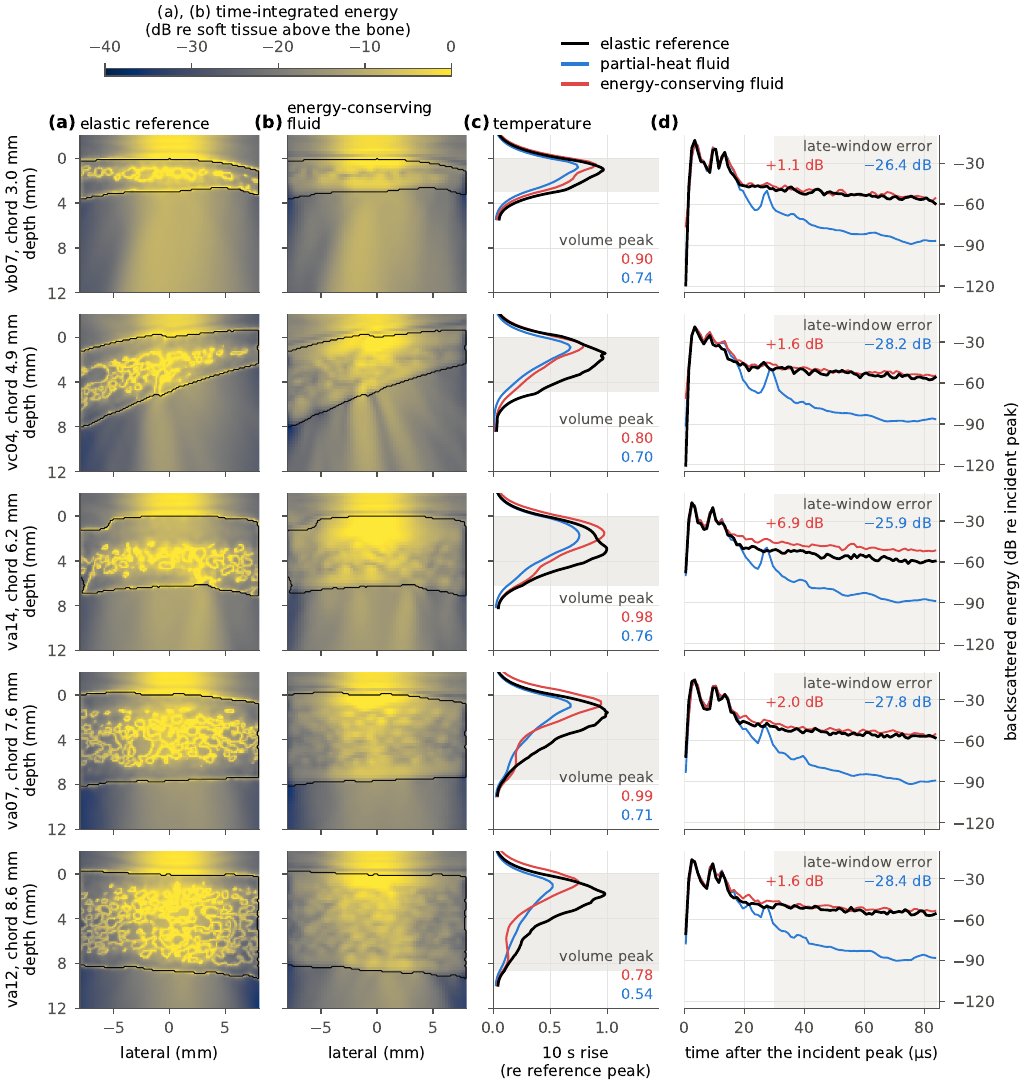}
\caption{The five vault sites with on-axis bone chord nearest the 10th, 30th, 50th, 70th and 90th percentiles of the 65
development and held-out sites. (a) Time-integrated kinetic energy of the elastic reference on the beam plane over
\SI{90}{\micro\second}, in dB re the soft tissue above the bone, bone outlined in black. (b) Time-integrated
$p^2$ of the energy-conserving fluid, same scale. (c) \SI{10}{\second} temperature rise against depth (maximum across
the beam plane) re the volume peak of the elastic reference, for the elastic reference (black), the partial-heat fluid
(blue) and the energy-conserving fluid (red), with the on-axis bone (gray) and each fluid's relative volume peak
printed. (d) Backscattered energy against time after the incident peak, in dB re the incident peak, with the late
window shaded and each fluid's error of the late level printed. Depth is relative to the outer surface.
Fluid fields in (b, c) are corrected for the one-cell offset of \S\ref{sec:geometry}.}
\label{fig:A-storyboard}
\end{figure}

Figure~\ref{fig:A-storyboard} shows five vault sites that span the range of bone thickness, chosen by a rule fixed
before any result was examined. The reference concentrates its kinetic energy in the trabecular walls, and the
energy-conserving fluid spreads it smoothly over the bone (a, b). The peak temperature rise of the partial-heat fluid
is 0.54 to 0.76 of the reference and its late backscatter is 26 to 28\,dB low. The energy-conserving fluid reaches 0.78
to 0.99 of the reference peak, and its late backscatter is 1.1 to 2.0\,dB high at four sites and 6.9\,dB high at va14
(c, d).

\subsection{Three-dimensional energy accounting}\label{app:budget}
At va01 the energy balance was computed from the full velocity field in a box that spans $|x|,|y|\le8.5$\,mm from the
backscatter plane, 2\,mm in front of the bone, to the monitor plane, 1.5\,mm past it. The incident energy
$E_{\rm inc}$ is the time integral of the flux $\mathbf J=-\boldsymbol\sigma\cdot\mathbf v$ of the bone-free run through
the top face. The backscattered energy is the flux of the scattered field (skull run minus bone-free run) through the
top face, and the transmitted and lateral energies are the fluxes of the total field through the bottom and the sides.
The absorbed energy is the time integral of $P_d$ in Eq.~\eqref{eq:energy}, and the stored energy is $\int(K+W)\,dV$.
The balance closes to 0.7\% of $E_{\rm inc}$ at the end of the \SI{90}{\micro\second} run of Fig.~\ref{fig:framework}.
Because the reference damps all velocity components at one rate, the split of the heat between compressional and shear
motion in Fig.~\ref{fig:framework} is also the split of the absorption. The part of the heating power that the split
assigns to neither motion is divided between them in proportion. The sum $W_P+W_S$ of Eq.~\eqref{eq:wpws} departs from
the exact strain energy at the interfaces of graded bone, so the shear share is also checked by a Helmholtz split of
the velocity.
\FloatBarrier

\section{Base medium and solver inputs}\label{app:maps}\label{app:masks}
\begin{figure}[p]\centering
\includegraphics[width=\linewidth]{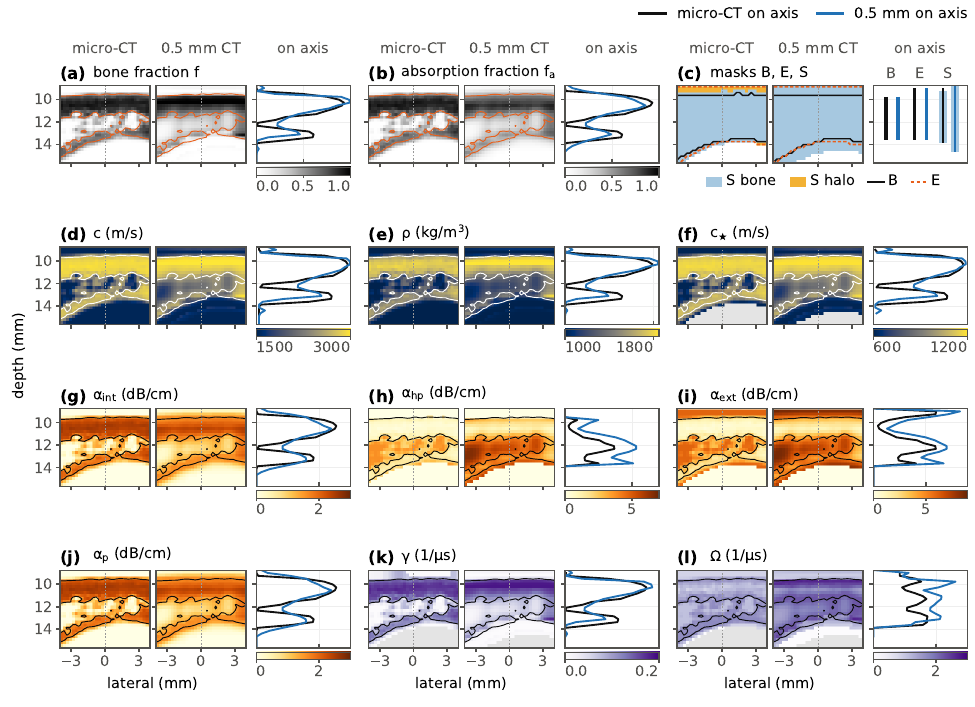}
\caption{Solver inputs of the energy-conserving fluid at va01 on the beam-axis plane. Each panel shows micro-CT (left
map) and 0.5\,mm clinical CT (right map), and the quantity on the beam axis (right, micro-CT black, 0.5\,mm clinical CT
blue), whose horizontal axis is the color scale drawn under it. (a) Bone fraction $f$. (b) Absorption fraction
$f_a$. (c) Store mask $S$, split into bone and two-cell halo, between-tables mask $B$ and extinction envelope $E$, with
bars for the extent of each mask on the axis. (d) Sound speed $c$. (e) Density $\rho$. (f) Store speed $c_\star$.
(g) Intrinsic absorption $\alpha_{\rm int}$. (h) Pore heat $\alpha_{hp}$. (i) Extinction $\alpha_{\rm ext}$.
(j) Absorption $\alpha_p$ applied to the pressure (Eq.~\eqref{eq:A-ap}). (k) Store damping $\gamma$. (l) Exchange rate
$\Omega$. Maps cover $\pm4$\,mm laterally and 8.8 to 15.7\,mm in depth, with the micro-CT bone outline at $f=0.5$ and
the beam axis dotted. Gray cells lie outside the store mask.}
\label{fig:inputs}
\end{figure}

This appendix gives the base medium of Eq.~\eqref{eq:model}, which sets the power that the fluid converts, and its
discretization. The fluid solver uses 6 points per wavelength and a Courant number of 0.1, with one value per
\SI{257}{\micro\meter} cell for the sound speed $c$, the density $\rho$ and the absorption. The energy-conserving fluid
also uses the four fields of the shear store (Appendix~\ref{app:goldenrule}). All are functions of the bone fraction
(Fig.~\ref{fig:inputs}). The absorption is independent of frequency, like the damping of the elastic reference.

The micro-CT fraction is smoothed by a Gaussian prefilter and resampled linearly to the solver grid. The lateral
sampling pitch of the slab is \SI{260.2}{\micro\meter} instead of \SI{256.7}{\micro\meter}, which compresses the fluid
inputs laterally (\S\ref{sec:geometry}). The absorption fraction $f_a$ equals $f$ on micro-CT and differs from it on
clinical input (Appendix~\ref{app:clinical}).

The base medium takes the linear mixture of the elastic reference (Fig.~\ref{fig:inputs}d, e),
\begin{equation}
  \rho=\rho_w+(\rho_b-\rho_w)f,\qquad M=(1-f)\rho_wc_w^2+f\rho_bc_b^2,\qquad c=\sqrt{M/\rho},
  \label{eq:A-mech}
\end{equation}
with the soft-tissue and cortical values of \S\ref{sec:elastic}. The modulus $M$ is the P-wave modulus of the
reference. This Voigt (iso-strain) average is the upper end of the Voigt--Reuss bracket
\citep{hill1952elastic,hashin1963variational}. The long-wave limit for layers normal to the beam is the Reuss average
\citep{backus1962long}, but here the mixture acts within one cell, where it is the constitutive law of the reference.

The three absorption maps of Eq.~\eqref{eq:model} use $f_a$ (Fig.~\ref{fig:inputs}g--i),
\begin{equation}
  \alpha_{\rm int}=\alpha_0f_a\frac{c_b}{c},\qquad \alpha_{hp}=k_{hp}(1-f_a)B,\qquad
  \alpha_{\rm ext}=k_{xp}(1-f_a)E .
  \label{eq:A-abs}
\end{equation}
Here $\alpha_0$ is the absorption of cortical bone, $k_{hp}$ and $k_{xp}$ the constants fitted per input in
\S\ref{sec:protocol}, $B$ the between-tables mask and $E$ the extinction envelope (Fig.~\ref{fig:inputs}c). The
intrinsic term peaks in the cortical tables and the conversion terms in the pores. The naive fluid passes
$\alpha_{\rm int}$ to the solver, and the partial-heat fluid passes $\alpha_{\rm int}+\alpha_{hp}+\alpha_{\rm ext}$, of
which it counts $\alpha_{\rm int}+\alpha_{hp}$ as heat. The energy-conserving fluid applies to the pressure the
absorption
\begin{equation}
  \alpha_p=\begin{cases}\alpha_{\rm int} & \text{on } S,\\ \alpha_{\rm int}+\alpha_{hp}+\alpha_{\rm ext} &
  \text{elsewhere,}\end{cases}
  \label{eq:A-ap}
\end{equation}
where $S$ is the store mask (Fig.~\ref{fig:inputs}c, j).

The between-tables mask $B$ runs, per beam column, from the outer to the inner tissue-facing table surface. Each
surface is the first found from the soft-tissue side by either of two criteria. The crossing of $f$ smoothed laterally
over about 2\,mm (0.5 for the outer and 0.3 for the inner surface) finds a table interrupted by a pore, and the
unsmoothed crossing $f>0.5$ keeps a thin or steeply inclined table. A thin, porous inner table is also found by the
depth below which the column still holds 0.1\,mm of bone-equivalent thickness. The envelope $E$ is the set of cells
whose fraction smoothed by a Gaussian of $\sigma\approx1$\,mm exceeds 0.2. It leaves out the center of large pores,
under 5\% of the pore space between the tables at most development sites and 57\% at the most porous one. In the median
over the 65 sites, $E$ extends 0.69\,mm above and 0.68\,mm below the micro-CT bone. Because the constants of the base
medium were fitted with these masks, the extinction they place in the soft tissue is part of the calibrated medium.

We tested the form of the base medium against controls, each refitted on the 15 development sites and evaluated by
nested leave-one-out cross-validation with the loss of Eq.~\eqref{eq:loss} (Appendix~\ref{app:gr-test}). Restricting
the extinction to the bone between the tables raises the cross-validated loss from 0.97 to 1.10 with micro-CT input.
An interface-density factor $|\nabla f|$, closer to where the reference converts, fits almost as well (loss 1.00)
but is not conserved by the blur of a clinical scanner. The masks cover the bone that contains the shear energy of
the reference (Fig.~\ref{fig:A-conversion}). At va01, 99.1\% of the time-integrated shear energy on the central plane
within the slab lies inside $E$ and 90\% inside $B$.
\FloatBarrier

\section{Error metrics and temperature calculation}\label{app:scoring}
This appendix defines the 12 metrics of \S\ref{sec:obs}, their tolerances and the temperature calculation.
Both solvers are evaluated on the particle velocity on the central depth--lateral plane through the beam axis. The fluid
velocity is recovered from three adjacent pressure planes through the momentum equation. The source plane is
0.625\,mm into the slab and the monitor plane 1.5\,mm past the last bone voxel. The heat is
integrated over a fixed box, $\pm8$\,mm laterally and from 3\,mm before to 1\,mm past the bone. Each run is normalized
to the same incident intensity 2\,mm before the bone. The heat is $P_d$ of Eq.~\eqref{eq:energy} for the reference,
$q$ of Eq.~\eqref{eq:qstore} for the energy-conserving fluid and $q$ of Eq.~\eqref{eq:qs} for the partial-heat fluid.

The backscatter metrics use the scattered field 2\,mm in front of the bone relative to the incident peak, and the
specular echo is its on-axis peak. The transmitted coda uses the off-axis field ($3\le|y|\le8$\,mm) at the monitor
relative to the focal peak. The four late metrics use the energy on these two planes, averaged over
$|y|\le8$\,mm in \SI{1}{\micro\second} bins, with the scattered depth velocity in backscatter and
$|\mathbf v|^2$ in transmission. The tolerances of the backscatter tail, off-axis backscatter and transmitted coda were
set above the change of each metric between two reference grids on an independent skull sample
(Table~\ref{tab:reverb}). The transmitted late tail changes by
14\,dB between the grids and is therefore not used for calibration. The calibration loss of the base medium
(\S\ref{sec:protocol}) is
\begin{equation}
  \mathcal J=\frac17\Bigl[\sum_{m=1}^{6}\Bigl(\frac{e_m}{\tau_m}\Bigr)^2+\Bigl(\frac{e_{\rm shape}}{0.10}\Bigr)^2\Bigr],
  \label{eq:loss}
\end{equation}
where $e_m$ are the errors of IL, heat and the four window reverberation metrics, $\tau_m$ their tolerances and
$e_{\rm shape}$ the axial heat-shape error.

\begin{table}[!htbp]\centering\small
\caption{Reverberation metrics of the elastic reference on an independent skull sample at two grid spacings (dB
relative to the incident or focal peak, depth velocity, without subtraction of the bone-free field), and their tolerances.}
\label{tab:reverb}
\smallskip
\begin{tabular}{lccc}
\toprule
metric & \SI{40}{\micro\meter} & \SI{128}{\micro\meter} & tolerance (dB)\\
\midrule
backscatter tail, 6--14\,\si{\micro\second} after the incident peak & $-28.6$ & $-28.5$ & 1.5\\
off-axis backscatter, 3--9\,\si{\micro\second} & $-27.4$ & $-27.5$ & 2.0\\
transmitted off-axis coda, 2--8\,\si{\micro\second} after the focal peak & $-25.0$ & $-26.3$ & 3.0\\
transmitted tail, 8--12\,\si{\micro\second} & $-16.8$ & $-31.0$ & ---\\
specular echo & --- & --- & 2.0\\
\bottomrule
\end{tabular}
\end{table}

Table~\ref{tab:grtest-ci} gives the intervals and rms errors of the held-out micro-CT test summarized in
Table~\ref{tab:grtest}.

\begin{table}[!htbp]\centering\small
\caption{Errors at the 50 held-out vault sites with micro-CT input, mean error with 95\% $t$-interval and rms error
(in parentheses). Heat, peak $\Delta T$ and FWHM are evaluated against the reference heat to full decay. The rms of a
log ratio is given as 100 times its value. Units and scales as in Table~\ref{tab:grtest}.}
\label{tab:grtest-ci}
\smallskip
\setlength{\tabcolsep}{4pt}
\begin{tabular}{lcll}
\toprule
observable & scale & energy-conserving fluid & partial-heat fluid\\
\midrule
IL & 10 & $+8.3$ [$+3.5$, $+13.4$] (17.7) & $-0.2$ [$-4.3$, $+4.1$] (14.7)\\
specular echo & 2 & $-1.42$ [$-1.70$, $-1.14$] (1.73) & $-1.42$ [$-1.71$, $-1.13$] (1.74)\\
transmitted coda & 3 & $+3.03$ [$+2.46$, $+3.60$] (3.62) & $+1.90$ [$+1.35$, $+2.45$] (2.70)\\
heat & 10 & $-3.6$ [$-7.4$, $+0.3$] (14.3) & $-45.0$ [$-47.0$, $-42.8$] (61.2)\\
peak $\Delta T$ & 10 & $-4.3$ [$-9.2$, $+1.0$] (19.1) & $-25.6$ [$-29.9$, $-21.1$] (36.2)\\
FWHM & 10 & $-6.4$ [$-8.0$, $-4.8$] (8.9) & $-12.7$ [$-14.0$, $-11.3$] (14.5)\\
late backscatter & 3 & $+3.41$ [$+2.82$, $+4.01$] (3.99) & $-25.39$ [$-26.33$, $-24.45$] (25.60)\\
late transmitted & 3 & $+2.02$ [$+1.31$, $+2.72$] (3.19) & $-34.78$ [$-35.55$, $-34.00$] (34.88)\\
backscatter tail & 1.5 & $+1.27$ [$+0.93$, $+1.60$] (1.72) & $+1.08$ [$+0.76$, $+1.41$] (1.56)\\
backscatter decay & 0.05 & $-0.01$ [$-0.02$, $+0.00$] (0.05) & $-0.56$ [$-0.60$, $-0.53$] (0.57)\\
transmitted decay & 0.05 & $-0.02$ [$-0.03$, $-0.01$] (0.04) & $-0.81$ [$-0.84$, $-0.78$] (0.81)\\
off-axis backscatter & 2 & $+1.77$ [$+1.46$, $+2.09$] (2.08) & $+1.66$ [$+1.35$, $+1.97$] (1.99)\\
\bottomrule
\end{tabular}
\end{table}

The temperature rise is obtained from the incident-normalized heat by the Pennes bioheat equation
\citep{pennes1948analysis} over the box for 10\,s, without perfusion and with insulating boundaries, for an exposure
of 1\,MHz and 5.5\,W through a 6\,mm aperture. The thermal properties of cortical skull are from the IT'IS database v4.2 \citep{itis2024database} (density
\SI{1908}{\kilogram\per\cubic\meter}, specific heat \SI{1312.8}{\joule\per\kilogram\per\kelvin}, conductivity
\SI{0.32}{\watt\per\meter\per\kelvin}), those of the soft tissue and pore fluid are of water, and they are mixed
linearly in $f$.\label{app:apps}

\subsection{Window heat law of the partial-heat fluid}\label{app:transport}
The partial-heat fluid is the base medium alone, with the conversion applied as the sinks of Eq.~\eqref{eq:qtot}. Its
heat follows a window heat law fitted to \SI{24}{\micro\second} references, in which
\begin{equation}
  \eta=\frac{\alpha_{hp}}{\alpha_{hp}+\alpha_{\rm ext}}
  \label{eq:eta}
\end{equation}
is the intensity-weighted share of the converted power deposited as heat within the window. The rest is lost from the
model without becoming heat. In the elastic bone the converted energy is absorbed along the path of the shear motion
that transports it. The heated share is therefore placed laterally over the mean path
\begin{equation}
  L=\frac{\eta}{\langle\beta_s\rangle},\qquad \beta_s=\frac{2\alpha_0c_bf}{c_s(f)},
  \label{eq:L}
\end{equation}
with $\beta_s$ the absorption per unit path of a shear wave of speed
$c_s(f)=[f\rho_bc_{s,b}^2/\rho(f)]^{1/2}$, averaged over the bone between the table surfaces. If this wave also leaks at
the rate $\beta_\ell$, it absorbs the fraction $\eta=\beta_s/(\beta_s+\beta_\ell)$ over the mean path
$1/(\beta_s+\beta_\ell)$, which gives Eq.~\eqref{eq:L}. Only the transverse share
$\chi=1-\sum fv_z^2/\sum f|\mathbf v|^2$ of the dissipation of the reference is moved, which is 0.49 to 0.57 for
$f<0.6$ and 0.34 to 0.36 in dense bone. The kernel $K_L$ of unit sum is the in-plane projection of an isotropic path
with mean $s_wL$. Its spread, $s_w=0.6$ for micro-CT and 0.5 for clinical input, was fitted to the development
temperatures. The heat is
\begin{equation}
  q=\bigl(1-\chi(f)\bigr)\,q_0+K_L\ast\bigl[\chi(f)\,q_0\bigr],\qquad q_0=2\alpha_{\rm heat}I .
  \label{eq:qs}
\end{equation}
The diffuse reservoir of \S\ref{sec:reservoir} accounts for the mean size of $\eta$. Energy converted \SI{15}{\micro\second} before the end of the window deposits on average a fraction 0.30 of itself as heat over the 15 development sites, compared with a mean of 0.31 for $\eta$. The mean of $\eta$ is thus set mostly by the length of the window. The cross-validated peak
error of the law is $-0.1\%$ on the window targets, but its peak is 22.6\% low against the full-decay targets of the
development sites.
\FloatBarrier

\section{Shear store}\label{app:goldenrule}
This appendix gives the parameters of the shear store, derives its exchange rate and tests both. The store mask $S$
is the set of cells with $f>0$, with enclosed cavities filled, grown by two halo cells onto the soft tissue where the
base medium applies its extinction. The store speed $c_\star=c/16^{1/3}$ is 611 to \SI{1188}{\meter\per\second} at
va01, which gives at least 2.4 and on average 3.7 points per store wavelength at 1\,MHz, and the store modulus is
$K_s=\rho c_\star^2$ (Fig.~\ref{fig:inputs}f). The damping $\gamma=2\alpha_0c_bf$, with $\alpha_0$ in nepers per meter,
is \SI{0.186}{\per\micro\second} at $f=1$ and zero in the pores, and halo cells take the damping of the nearest bone
cell (Fig.~\ref{fig:inputs}k). From 40 to \SI{80}{\micro\second} at va01 the store holds 0.986 of the potential energy
of the bone on the beam plane, whereas the shear share is 0.955 in the reference. The exchange rate is
\begin{equation}
  b=\pm\,\Omega\,\frac{c}{c_\star},\qquad \Omega^2=\frac{4\Gamma_c}{\Delta x^3g_s},\qquad
  \Gamma_c=2c\,(\alpha_{hp}+\alpha_{\rm ext}),
  \label{eq:A-b}
\end{equation}
with $\Omega$ the rotation rate of Eq.~\eqref{eq:omega}, $g_s$ the lattice density of states of the store at
$c_\star$, $\Gamma_c$ the energy conversion rate of the base medium, with $\alpha$ in nepers per meter, and a sign drawn independently in each
cell (Fig.~\ref{fig:inputs}l). Over the development sites at most 0.5\% of the extinction lies outside $S$, where
$\alpha_p$ of Eq.~\eqref{eq:A-ap} keeps it as a loss.

The store field $p_s$ and its velocity $\mathbf w$ obey a second-order staggered scheme on the fluid grid, with the
dispersion relation $\omega=(2c_\star/\Delta x)\bigl[\sum_i\sin^2(k_i\Delta x/2)\bigr]^{1/2}$. The density of states
$g_s$ of Eq.~\eqref{eq:goldenrule} is computed from it over the wavevectors of the grid with $|k_i|\le\pi/\Delta x$,
per unit volume and frequency, and averaged over a Gaussian band of standard deviation 0.25\,MHz around 1\,MHz. Near the frequency $c_\star/(\pi\Delta x)$ a wave along a grid axis reaches the zone boundary, its group velocity
vanishes and a frequency interval has more modes than in the continuum, which gives the lattice ratios $N$ of
\S\ref{sec:shearstore}.

The exchange rotates the normalized fields $p/\sqrt M$ and $p_s/\sqrt{K_s}$ at the local rate $\Omega$ with a sign
that is independent from cell to cell. The signed rate has zero mean and a white spatial spectrum of power
$\overline{\Omega^2}\Delta x^3$. It therefore couples a plane pressure wave to all store modes of the same frequency with equal
strength. The rotating-wave approximation keeps the part of the coupling that oscillates at the difference of the two
mode frequencies and drops the part at their sum, which averages out when $\Omega\ll\omega$. Appendix~\ref{sec:gridexample} checks this condition. The matrix element
between one pressure mode and one store mode is then $\Omega/2$, and Fermi's golden rule, with $g_s/2\pi$ the density
of states per unit angular frequency, gives $\Gamma_{ps}=2\pi(\Omega/2)^2\Delta x^3g_s/(2\pi)$, the first rate of
Eq.~\eqref{eq:goldenrule}. The reverse process has the density of states of the pressure field, so the two rates differ
by the factor $N$. Without damping the staggered leapfrog conserves a time-centered discrete energy.

\begin{figure}[!htbp]\centering
\includegraphics[width=0.6\linewidth]{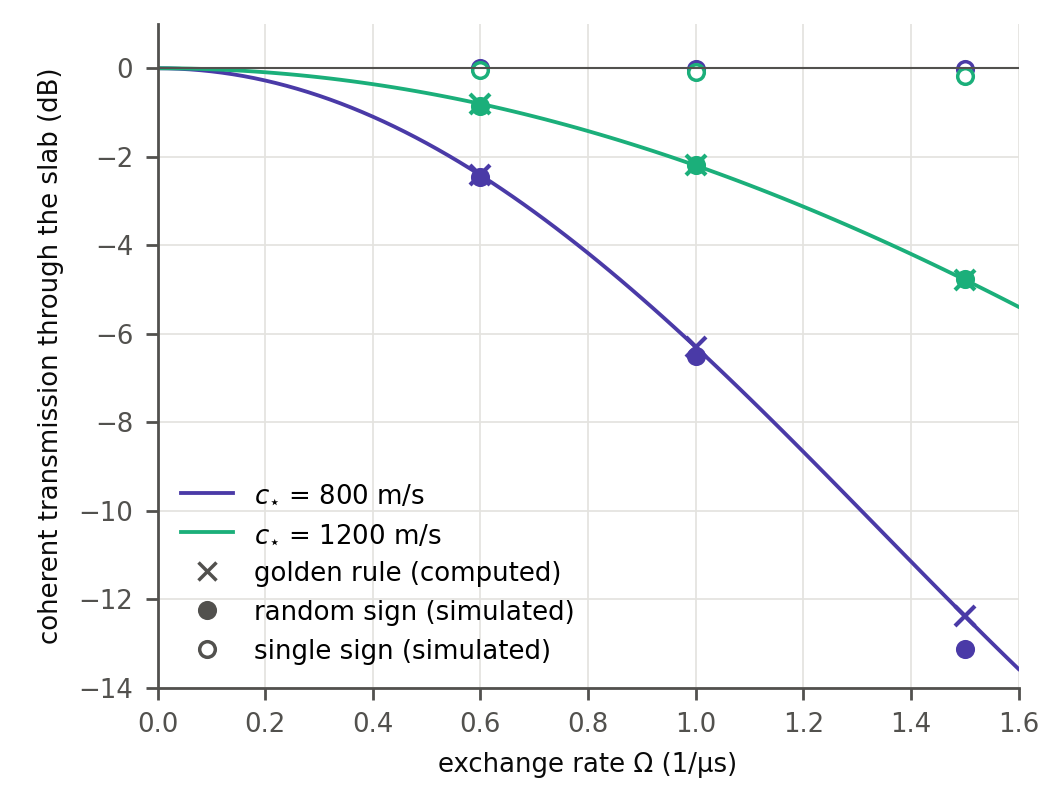}
\caption{Coherent transmission through a 10.3\,mm slab holding the shear store against the exchange rate $\Omega$, in two
dimensions, for store speeds $c_\star$ of 800 and \SI{1200}{\meter\per\second}. Crosses, the golden-rule prediction of
Eq.~\eqref{eq:goldenrule} at the three simulated rates. Lines, $a_1\Omega^2+a_2\Omega^4$ fitted through them. Filled
circles, simulations with an independent random sign of the exchange in each cell. Open circles, the same exchange with a
single sign.}
\label{fig:gr-rate}
\end{figure}

Figure~\ref{fig:gr-rate} checks the forward rate $\Gamma_{ps}$ of Eq.~\eqref{eq:goldenrule} in two dimensions, where it can
be measured directly. A plane wave in a homogeneous medium with $c=\SI{2000}{\meter\per\second}$ crosses a slab of
thickness $d=10.3$\,mm that contains the undamped store, and its laterally averaged coherent transmitted energy is
compared with the run without exchange. The prediction, with no free constant, is the band average over the frequency
$\nu$ of $\exp[-\Gamma_{ps}(\nu)d/c]$ with the two-dimensional lattice density of states. The random-sign exchange follows
it to within 0.2\,dB for losses up to 6.5\,dB and to within 0.76\,dB at 13\,dB. With a single sign the exchange removes
at most 0.17\,dB, because a coupling without disorder links the pressure wave only to the detuned store wave of equal
wavenumber, and the energy passes back and forth without accumulating in the store.

The heat that the store will still deposit after the \SI{90}{\micro\second} simulation is added as for the reference, by an
exponential fitted to the heating power over the last \SI{30}{\micro\second}. The full-decay heat is 1.048 times the
\SI{90}{\micro\second} heat over the development sites and 1.052 over the 50 test sites.

\subsection{Grid-dependent parameters}\label{sec:gridexample}
Several parameters of the store depend on the cell size, through the correlation length of the random exchange, the
lattice density of states and the masks (Table~\ref{tab:gridexample}). The golden rule requires $\Omega\ll2\pi f_0$. On
micro-CT input $\Omega$ stays below a third of $2\pi f_0$. With 0.5\,mm clinical input it reaches
\SI{2.66}{\per\micro\second} at va01, 0.42 of $2\pi f_0$, where Eq.~\eqref{eq:goldenrule} is a rougher approximation.
The realized density-of-states ratio exceeds the continuum value of 16 by a factor of 1.1 to 2.1. A different grid
changes these parameters but not the constants of the medium or the relations of Eqs.~\eqref{eq:goldenrule}
and~\eqref{eq:omega}.

\begin{table}[!htbp]\centering\small
\caption{Grid-dependent parameters of the energy-conserving fluid on the solver grid of this study ($f_0=1$\,MHz).}
\label{tab:gridexample}
\begin{tabular}{@{}lll@{}}
\toprule
Parameter & Value & Set by \\
\midrule
Cell size $\Delta x$ (isotropic) & \SI{257}{\micro\meter} & six points per wavelength (Appendix~\ref{app:maps}) \\
Correlation length of the sign of $b$ & $\Delta x$ & one random sign per cell \\
Realized $N=g_s/g_p$ at $c=1500$, 2250, \SI{3000}{\meter\per\second} & 18.0, 32.9, 25.0 & lattice of the store (continuum 16) \\
Largest $\Omega$, micro-CT development sites & \SI{1.73}{\per\micro\second} & Eq.~\eqref{eq:omega} \\
Angular drive frequency $2\pi f_0$ & \SI{6.3}{\per\micro\second} & drive \\
\bottomrule
\end{tabular}
\end{table}
\subsection{Sensitivity to store components and random seed}\label{app:gr-ablation}
Table~\ref{tab:gr-ablation} changes one ingredient of the store at a time on the 15 development sites. With an
exchange of one sign the late levels are 15 to 16\,dB below the reference, compared with 26 and 34\,dB without the
store, and the peak rise is 25\% low, about as without it. An exchange without disorder thus fills the store only in part, as in two dimensions. Both conversion terms must be transferred to the store. Without a halo most errors
are similar, but the heat is 0.34\,dB low because the extinction outside the store is lost. The halo must be damped,
because otherwise the store re-radiates from the soft tissue and raises the late backscatter. Over four seeds of the
random sign the 15-site means have standard deviations of 0.14\,dB in the late backscatter and 0.7\% in the peak
temperature rise.

\begin{table}[!htbp]\centering\small
\caption{One-ingredient ablation of the shear store on the 15 development sites. Mean errors against the elastic reference,
with the heat of the \SI{90}{\micro\second} simulation in dB against the full-decay reference and arithmetic means of the
peak-rise errors. The peak rise without store is that of the window heat law of the partial-heat fluid. Abbreviations bs
and tx denote backscatter and transmission.}
\label{tab:gr-ablation}
\smallskip
\begin{tabular}{lrrrrrrr}
\toprule
 & IL & late bs & late tx & bs decay & tx decay & heat & 10\,s peak\\
 & (dB) & (dB) & (dB) & (dB/\si{\micro\second}) & (dB/\si{\micro\second}) & (dB) & (\%)\\
\midrule
energy-conserving fluid & $+0.48$ & $+4.32$ & $+1.20$ & $+0.01$ & $-0.03$ & $-0.03$ & $-0.8$\\
without store & $-0.10$ & $-25.79$ & $-34.44$ & $-0.59$ & $-0.80$ & & $-22.6$\\
single sign & $+2.36$ & $-16.40$ & $-15.19$ & $-0.53$ & $-0.50$ & $-3.07$ & $-25.5$\\
$\gamma\times0.5$ & $+0.48$ & $+6.95$ & $+4.45$ & $+0.06$ & $+0.04$ & $-0.72$ & $-14.2$\\
$\gamma\times2$ & $+0.49$ & $+0.12$ & $-3.65$ & $-0.07$ & $-0.13$ & $+0.34$ & $+13.6$\\
lattice $c_\star$ ($N=16$) & $+0.61$ & $+4.11$ & $+2.22$ & $-0.01$ & $-0.05$ & $-0.43$ & $-11.1$\\
$c_\star=\SI{1500}{\meter\per\second}$ & $+0.27$ & $-4.74$ & $-2.87$ & $-0.30$ & $-0.31$ & $-0.95$ & $-14.3$\\
$k_{hp}$ as heat on $p$ & $+0.25$ & $+3.38$ & $-2.02$ & $+0.01$ & $-0.04$ & $+0.34$ & $+15.2$\\
$k_{xp}=0$ & $+2.18$ & $-7.53$ & $-5.77$ & $-0.19$ & $-0.14$ & $-1.64$ & $-20.2$\\
$k_{hp}=0$ & $+1.35$ & $+3.77$ & $-0.43$ & $+0.01$ & $-0.05$ & $-0.59$ & $-9.3$\\
no halo & $+0.48$ & $+4.08$ & $-0.13$ & $+0.02$ & $-0.05$ & $-0.34$ & $+0.0$\\
undamped halo & $+0.48$ & $+7.37$ & $+1.87$ & $+0.08$ & $-0.01$ & $-0.42$ & $-4.7$\\
\bottomrule
\end{tabular}
\end{table}

\subsection{Porosity-resolved stores}\label{app:porosity-stores}
After the held-out test we built three stores that follow the local pore fraction of the bone, called stores A, B
and C, to find the origin of the excess late backscatter. They keep the base medium and the golden-rule exchange and
differ in the extent, input, capacity and damping of the store. Store A receives the share
$w=\min(1,\phi_{\rm col}/0.53)$ of the conversion of the base medium, with $\phi_{\rm col}$ the laterally smoothed
porosity of each column of the bone envelope. Store B adds maps of the capacity and damping fitted on 40 elastic references, those of
the 15 development sites and of 25 of the 50 held-out sites. Store C uses a three-dimensional envelope instead of the column-by-column one. On the 30 additional sites with micro-CT input
the mean errors of store B lie within tolerance for 10 of the 12 metrics, compared with 9 for the energy-conserving
fluid, 8 for store A and 5 for store C (Table~\ref{tab:protocols}). Stores A and B remove the
late-backscatter excess ($-1.72$ and $+0.70$\,dB versus $+4.18$\,dB), which is consistent with an excess of conversion transferred to the uniform store. However, both narrow the
heat (FWHM $-13.2$ and $-13.4\%$ versus $-7.1\%$).
\FloatBarrier

\section{Clinical CT}\label{app:clinical}
\begin{figure}[!htbp]\centering
\includegraphics[width=\linewidth]{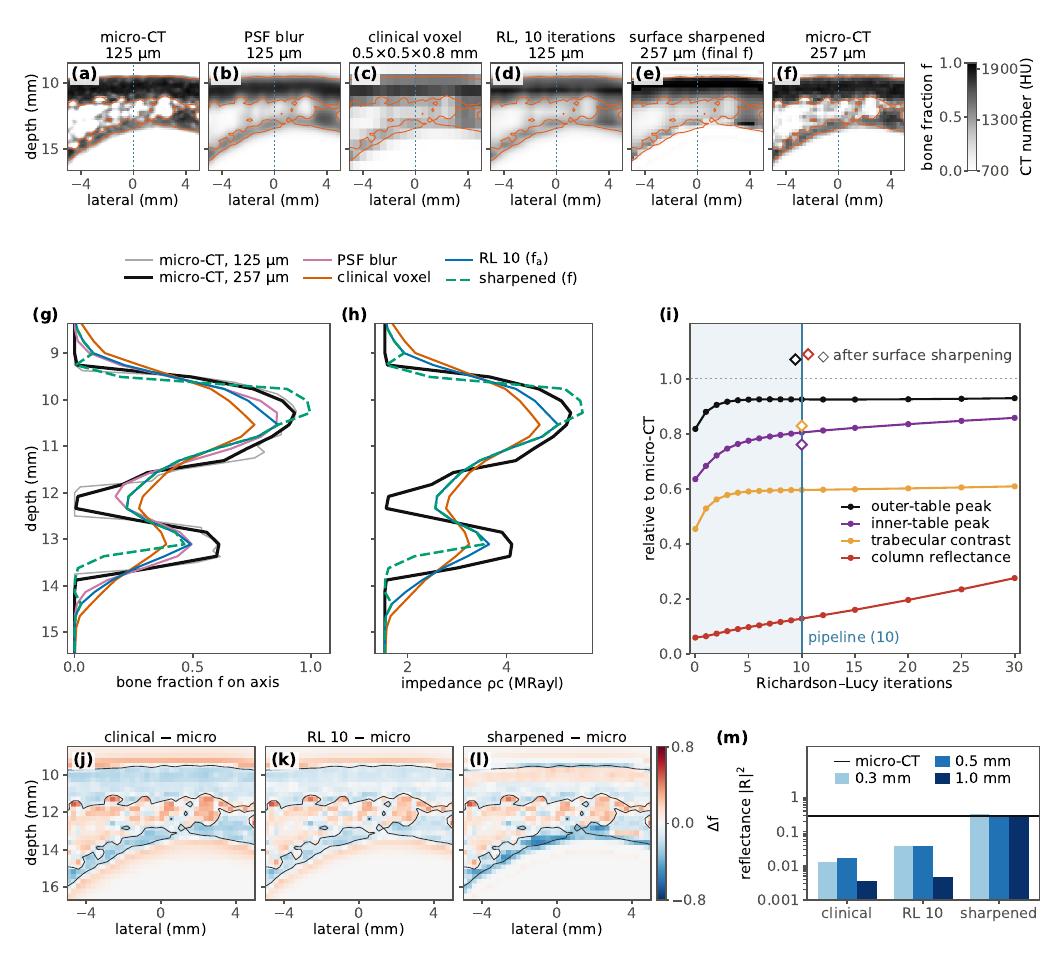}
\caption{Processing chain of the 0.5\,mm clinical CT at va01 on the beam-axis plane, with the micro-CT outline at
$f=0.5$ (orange) and the beam axis (dotted). (a) Micro-CT bone fraction on the \SI{125}{\micro\meter} grid. (b) After
the point-spread function. (c) Resampled to the clinical voxel. (d) After ten Richardson--Lucy iterations. (e) After
surface sharpening on the \SI{257}{\micro\meter} solver grid. (f) Micro-CT fraction on the solver grid. Gray scale 0 to 1
in $f$. (g) Bone fraction, with the \SI{125}{\micro\meter} micro-CT in gray, and (h) impedance $\rho c$ along the beam
axis. (i) On-axis peak fraction of the outer and inner tables, sub-millimeter contrast inside $B$ and band-averaged
reflectance of the on-axis column, relative to micro-CT, against the number of iterations, with the values after
sharpening (diamonds). (j--l) Difference from the micro-CT fraction of the clinical, deconvolved and sharpened fractions
on the solver grid. (m) Reflectance $|R|^2$ of the on-axis column at each stage for 0.3, 0.5 and 1.0\,mm input in the
one-dimensional model (Gaussian band of standard deviation 0.25\,MHz around 1\,MHz), with the micro-CT value (line).}
\label{fig:A-deconv}
\end{figure}

This appendix describes how clinical CT is emulated, how the fluid inputs are recovered from it, and why the clinical
peak temperature is low. The clinical CT is forward-modeled from each micro-CT slab (Fig.~\ref{fig:A-deconv}a--c). The
fraction is mapped to Hounsfield units by $\mathrm{HU}=700+1273f$, the inverse of the ramp of \S\ref{sec:sims}, blurred by
an anisotropic Gaussian point-spread function, resampled to the clinical voxel, mapped back to $f$ and interpolated to the
\SI{125}{\micro\meter} grid. The three assumed protocols, from high-resolution to routine, have in-plane widths (full
width at half maximum) of 0.3, 0.5 and 1.0\,mm, slice widths of 0.6, 0.8 and 1.6\,mm along the beam and voxels of
$0.4^2\times0.6$, $0.5^2\times0.8$ and $0.7^2\times1.0$\,mm.

The blur conserves the bone volume to within 0.12\% but not the interfaces (Fig.~\ref{fig:A-deconv}g, h, j). On the beam
axis of va01 at 0.5\,mm it lowers the peak fraction of the outer table from 0.930 to 0.761 and of the inner table from
0.610 to 0.388, and it widens the 10 to 90\% rise of the outer table from 0.64 to 1.46\,mm, about the wavelength in soft
tissue. In a lossless
one-dimensional transfer-matrix model of the on-axis column, averaged over the band of the drive, the reflectance $|R|^2$
falls from 0.288 to 0.017 (Fig.~\ref{fig:A-deconv}m).

Because the point-spread function is known, we invert it with the Richardson--Lucy iteration
\citep{richardson1972bayesian,lucy1974iterative}. With $g$ the clinical fraction on the \SI{125}{\micro\meter} grid
and $h$ a Gaussian kernel, each iteration updates the estimate $u_n$ as
\begin{equation}
  u_{n+1}=\Pi_{[0,1]}\Bigl\{u_n\,\Bigl[h\ast\frac{g}{h\ast u_n}\Bigr]\Bigr\},\qquad u_0=g,
  \label{eq:A-rl}
\end{equation}
where $\ast$ is convolution and $\Pi_{[0,1]}$ clips the estimate to the range of $f$. The kernel combines the
point-spread function with the box of the clinical voxel. All protocols use ten iterations. The deconvolved fraction, reduced to the solver grid as for micro-CT, is $f_a$ (Fig.~\ref{fig:A-deconv}d).

Ten iterations raise the outer-table peak to 0.861 and the inner-table peak to 0.491 (Fig.~\ref{fig:A-deconv}g, i).
However, they cannot restore the trabeculae, which the clinical voxel averages (Fig.~\ref{fig:A-deconv}a, c). The
sub-millimeter contrast, the standard deviation of $f$ minus its 1\,mm Gaussian average inside the micro-CT mask $B$,
falls to 0.45 of its micro-CT value after the blur and returns only to 0.60 after ten iterations (Fig.~\ref{fig:A-deconv}i, k). The reflectance of the column rises only to 0.037, an eighth of its
micro-CT value.

The surface sharpening $f\mapsto f^4/[f^4+(1-f)^4]$ within two cells of the two tissue-facing surfaces restores the
interfaces (Fig.~\ref{fig:A-deconv}e, l). On the axis of va01 it brings the outer rise to 0.39\,mm and the reflectance
to 0.313, 1.09 times the micro-CT value. Without it the deconvolved maps transmit 1.65 times the micro-CT intensity into
the soft tissue below the bone in the one-dimensional model over 65 sites. The sharpened fraction therefore sets $c$,
$\rho$ and the shear store. However, the sharpening removes a median 4.5\% of the bone volume over the 65 development and
held-out sites at 0.5\,mm, including part of the inner table where the deconvolved table stays below $f=0.5$. The
absorption maps and the masks $B$ and $E$ therefore use the fraction before sharpening, which conserves the bone volume
that absorbs. The diplo\"e keeps its deconvolved fraction.

The emulated CT is free of noise and beam hardening and images soft tissue and pores at the same 700\,HU. The inversion
to $f$ is therefore exact, and the deconvolution is an upper bound on what it would recover from a scan
(\S\ref{sec:disc-scope}). A scanner that images soft tissue at 0\,HU, inverted with the same end points, would keep
0.43 of the bone volume.

\FloatBarrier

\subsection{Clinical results on the held-out sites}\label{app:clinical-results}
\begin{figure}[!htbp]\centering
\includegraphics[width=\linewidth,height=0.6\textheight]{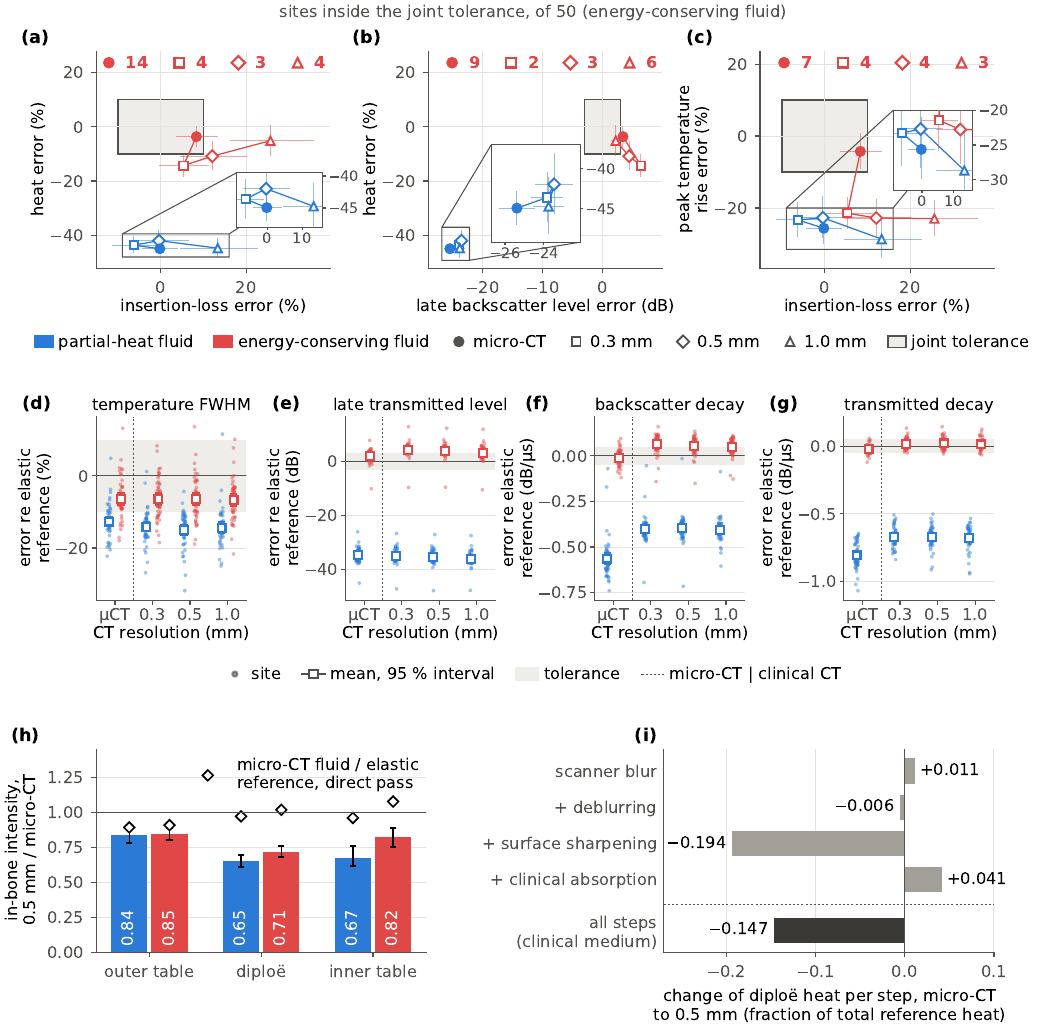}
\caption{(a) Insertion-loss error and (b) late backscatter level error against heat error over the
\SI{90}{\micro\second} simulation, and (c) insertion-loss error against peak temperature rise error after
\SI{10}{\second}, at the 50 held-out sites for the partial-heat fluid (blue) and the energy-conserving fluid (red).
Means with 95\% $t$-intervals for micro-CT (filled circles) and clinical CT at 0.3 (open squares), 0.5 (open
diamonds) and 1.0\,mm (open triangles). Gray box, joint tolerance, with the number of sites of the energy-conserving fluid
inside it printed per input. Insets magnify the means. (d) Errors of the FWHM of the temperature rise, (e) late
transmitted level, (f) backscatter and (g) transmitted decay rate per input at the same sites (dots), with means and 95\%
$t$-intervals (open squares) and tolerance (gray band). (h) In-bone intensity at 0.5\,mm relative to the micro-CT value of
the same fluid, median and interquartile range over the 65 development and held-out sites. Diamonds, direct-pass kinetic
energy of the micro-CT fluid relative to the compressional kinetic energy of the elastic reference. (i) Change of the
diplo\"e heat from micro-CT to 0.5\,mm input per processing step, as a fraction of the total heat of the elastic
reference, at 12 sites with a porosity-resolved store and micro-CT store maps, with the sum of the steps (dark bar).}
\label{fig:clinical}
\end{figure}

This section gives the site counts of the clinical test of \S\ref{sec:res-clinical} and the origin of the low peak
temperature. Continued to full decay, the heat error of the energy-conserving fluid is $-7.5\%$ [$-12.4$, $-2.4$] at
0.3\,mm and $-3.9\%$ [$-9.8$, $+2.4$] at 0.5\,mm. Its mean transmission and heat errors lie inside the joint tolerance on
micro-CT and outside it at all three CT resolutions (Fig.~\ref{fig:clinical}a). Both errors are within tolerance at 14 of
the 50 sites on micro-CT and at 4, 3 and 4 on clinical input, compared with at most 1 at any input for the partial-heat
fluid. The store keeps the late reverberation on clinical input (Fig.~\ref{fig:clinical}b, e--g), although its backscatter
decay error is $+0.05$ to $+0.06$\,dB/\si{\micro\second}, outside tolerance at 0.3 and 0.5\,mm. At these two
resolutions the two fluids have a similar peak-temperature deficit, and the energy-conserving fluid transmits about 12 percentage points more (Fig.~\ref{fig:clinical}c). The width of the
temperature rise changes little with the input (Fig.~\ref{fig:clinical}d).

The low peak temperature arises in the clinical base medium. On micro-CT the diplo\"e kinetic energy of the
partial-heat and energy-conserving fluids in the direct pass, 0 to \SI{3}{\micro\second}, is 0.97 and 1.02 of the
compressional kinetic energy of the elastic reference. With 0.5\,mm input the time-mean intensity in the diplo\"e falls to
0.715 of its micro-CT value for the energy-conserving fluid and to 0.65 for the partial-heat fluid
(Fig.~\ref{fig:clinical}h). Figure~\ref{fig:clinical}i separates the processing steps at 12 sites with a
porosity-resolved store (Appendix~\ref{app:porosity-stores}), in which only the sound speed, density and absorption maps
change. As a fraction of the total heat of the elastic reference, the sharpening of the two cortical surfaces changes the
diplo\"e heat by $-0.194$. The scanner blur, the deblurring and the clinical absorption change it by $+0.011$, $-0.006$
and $+0.041$, and all steps together by $-0.147$. The reference deposits 0.553 of its heat in the diplo\"e (33 sites),
so the sharpening removes about a third of this heat and all steps together about a quarter.
\FloatBarrier

\section{Test protocol and fitted constants}\label{app:gr-test}
This appendix records when the fluids and the criteria of their tests in \S\ref{sec:protocol} were fixed
(Table~\ref{tab:protocols}). The code and the constants of each fluid were fixed before the test sites were
simulated with it. The first pre-registration of the energy-conserving fluid set six bounds on its errors in the late
levels, decay rates, insertion loss, peak temperature rise and heat, and the fluid lies within all six. An amendment
20 minutes later replaced them by the 12 metrics and tolerances of \S\ref{sec:obs} without changing the fluid. By then
both fluids had been run at 19 of the 50 sites, and raw fluid values of the insertion loss and of four reverberation
quantities had been printed, but none had been compared with the reference. The amendment required all 12 mean errors
within tolerance, which neither fluid meets. The paper therefore reports the paired difference of the absolute errors,
which was registered with its 95\% $t$-interval as a secondary comparison. The Wilcoxon test with Holm correction, the
fraction of closer sites and the composite score were added after the test.

The 50 sites are held out for the shear store and for the fitted constants, but not for the form of the base medium.
The 25 vb sites belonged to the first blinded test of an earlier base medium, and the 25 vc sites tested its first
revision. The masks and the heat law were then revised twice with these results known, each time with all choices and
constants set on the development sites and on the bone geometry. The mean errors of the energy-conserving fluid lie
within tolerance for 11 metrics at the vc sites and for 10 at the vb sites.

The constants were fitted on \SI{24}{\micro\second} simulations of all 15 development sites, with $k_{hp}$ setting the
mean log heat error to zero and $k_{xp}$ minimizing the loss of Eq.~\eqref{eq:loss} at each input. The fitted values
are $k_{xp}=6$, 9, 9 and \SI{9}{\decibel\per\centi\meter} and $k_{hp}=3.70$, 6.54, 6.81 and
\SI{5.94}{\decibel\per\centi\meter} for micro-CT and for 0.3, 0.5 and 1.0\,mm clinical input. In a nested
leave-one-out cross-validation, which evaluates each site at constants fitted on the other 14, $k_{xp}$ differed only in
one fold at 1.0\,mm, and $k_{hp}$ varied by 0.32\,dB/cm on micro-CT and by 0.57 to 1.23\,dB/cm on clinical input.

\begin{table}[!htbp]\centering\small
\caption{Tests, with the date on which each fluid or protocol was fixed. Counts are the number of metrics whose mean error lies
within tolerance, and counts in parentheses are those of the comparator fluid on the same sites. The earlier base medium
was evaluated on 8 metrics of the \SI{24}{\micro\second} window.}
\label{tab:protocols}
\smallskip
\setlength{\tabcolsep}{3pt}
\resizebox{\linewidth}{!}{%
\begin{tabular}{lllll}
\toprule
fluid and protocol & fixed & sites & evaluated by & within tolerance\\
\midrule
earlier base medium, micro-CT & 2026-09-30 & 25 held-out, \SI{24}{\micro\second} & 8 window metrics & 8 of 8\\
energy-conserving fluid, micro-CT & 2026-10-23 & 50 held-out, \SI{90}{\micro\second} & six bounds & within all six\\
\quad amendment & 2026-10-23 & same & 12 metrics & 10 of 12 (partial-heat fluid, 5)\\
\quad clinical test & 2026-10-23 & same, 0.3/0.5/1.0\,mm & 12 metrics per input & 5, 5, 8 (partial-heat fluid, 4, 4, 3)\\
porosity-resolved store A & 2026-10-24 & 25 of the 50 held-out & 12 metrics & 9 of 12 (energy-conserving fluid, 12)\\
porosity-resolved stores B, C & 2026-10-24 & 30 additional sites & 12 metrics & 10 (8 at 28 sites) and 5 of 12\\
\quad store A as comparator & 2026-10-24 & same & 12 metrics & 8 of 12\\
\quad energy-conserving fluid as comparator & 2026-10-23 & same & 12 metrics & 9 of 12\\
\bottomrule
\end{tabular}}
\end{table}
\FloatBarrier

\section{Held-out errors by metric}\label{app:heldout}
\begin{figure}[!htbp]\centering
\includegraphics[width=\linewidth]{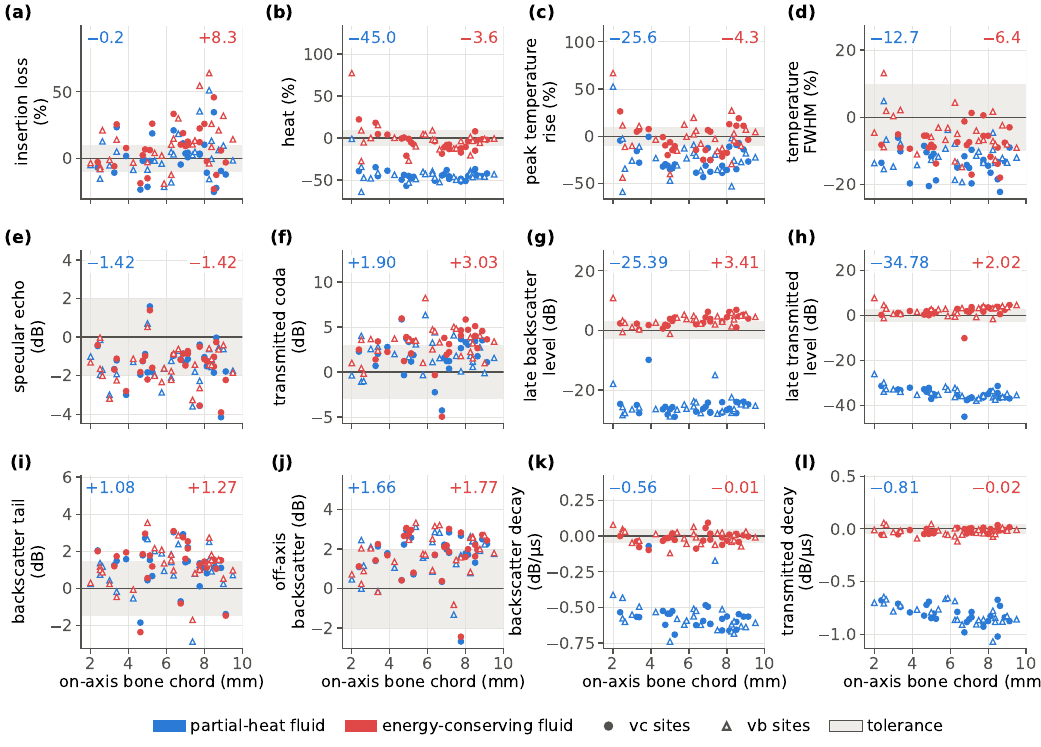}
\caption{Errors against the on-axis bone chord at the 25 vc (filled circles) and 25
vb sites (open triangles) with micro-CT input, for the partial-heat fluid (blue) and the energy-conserving fluid (red),
tolerance shaded, mean error printed. (a) Insertion loss, (b) heat, (c) peak and (d) FWHM of the temperature rise, (e)
specular echo, (f) transmitted coda, (g) late backscatter and (h) late transmitted level, (i) backscatter tail, (j)
off-axis backscatter, (k) backscatter and (l) transmitted decay rate. The reference heat is continued to full decay in
(b--d). Percent errors are $100[\exp(\bar e)-1]$ of the mean log ratio $\bar e$.}
\label{fig:A-validation-chord}
\end{figure}

This appendix gives the errors behind the held-out summary of \S\ref{sec:res-grtest} by metric group, the effect of the
geometric offsets and the errors at the 30 additional sites. Figure~\ref{fig:A-validation-chord} plots
each error against the on-axis bone chord. In transmission (Fig.~\ref{fig:A-validation-chord}a, e, f) the mean
insertion-loss error of the energy-conserving fluid lies within tolerance but its 95\% interval does not, and its
transmitted coda is 0.03\,dB past the tolerance. In the heat metrics (Fig.~\ref{fig:A-validation-chord}b--d) its error of the deposited heat decreases
weakly with the chord (Spearman $r_s=-0.30$, $p=0.03$), from $+1.7\%$ in the thinnest third of the sites to $-7.1$ and
$-5.4\%$ in the other two. With the fluid heat continued to full decay, it is $+1.4\%$ [$-2.2$, $+5.1$] over all sites.
The error of the peak temperature rise is independent of the chord ($r_s=-0.02$, $p=0.91$), but its rms is larger in the
thinnest third (25\%) than in the other two (15\%). In reverberation (Fig.~\ref{fig:A-validation-chord}g--l) the 95\%
intervals of both decay rates and of the late transmitted level lie within tolerance.

Figure~\ref{fig:validation} includes the raised-absorption fluid at the development factor $k=3.85$, run on the 50
held-out sites without refitting. This comparison was not pre-registered. Its insertion-loss error is $+5.5\%$
[$-1.7$, $+13.3$], but its heat is $+12.7\%$ [$+6.4$, $+19.4$] and its peak temperature rise $+134.2\%$ [$+117.4$,
$+152.3$] too high. Its late levels are 23.1 and 33.0\,dB too weak, and its mean errors lie within tolerance for 3 of
the 12 metrics. Transmission and heat errors are both within tolerance at 14 of the 50 sites for the energy-conserving
fluid, 2 for the raised-absorption fluid and 1 for the partial-heat fluid. These counts are low because the insertion
loss scatters between sites, with rms errors of 17.7, 25.2 and 14.7\% for the three fluids in the same order. Only the
energy-conserving fluid has mean errors inside the joint tolerances for transmission and heat and for transmission and
peak temperature.

The geometric offsets of \S\ref{sec:geometry} do not explain the late backscatter excess.\label{app:bias} We
measured their effect with the partial-heat fluid at 8 sites, 4 development and 4 held-out. The one-cell offset of the
fluid coordinates raises the insertion loss by 2.0\% and the heat by 3.7\% in the median and the off-axis backscatter by
0.87\,dB. The source position changes the median insertion loss and heat by less than 0.5\%. The clamped source planes of
the fluid reflect the skull echo 1.22 to 1.40 times more strongly than those of the reference, which raises the
backscatter tail by a median of 1.8\,dB and lowers both late levels by about 1\,dB. Subtracting these median changes from
the errors at the 50 held-out sites estimates the result for a matched reflection. The late errors of the
energy-conserving fluid would increase from $+3.41$ to $+4.55$\,dB in backscatter and from $+2.02$ to $+3.01$\,dB in
transmission, just past the tolerance.

The 30 additional sites, on which no model was fitted, show the same pattern. With micro-CT input the mean errors of the
energy-conserving fluid lie within tolerance for 9 of the 12 metrics, also on the 28-site subset, compared with 3 for the
partial-heat fluid. The heat error of the energy-conserving fluid is $-4.1\%$ [$-9.7$, $+2.0$] and its peak temperature
error $-5.0\%$ [$-11.2$, $+1.6$]. Its late backscatter level ($+4.18$\,dB), backscatter tail ($+2.26$\,dB) and off-axis
backscatter ($+2.29$\,dB) lie outside tolerance. The partial-heat fluid lies outside the last two as well.
\FloatBarrier

\section{Aperture size}\label{app:aperture}
\begin{figure}[!htbp]\centering
\includegraphics[width=\linewidth]{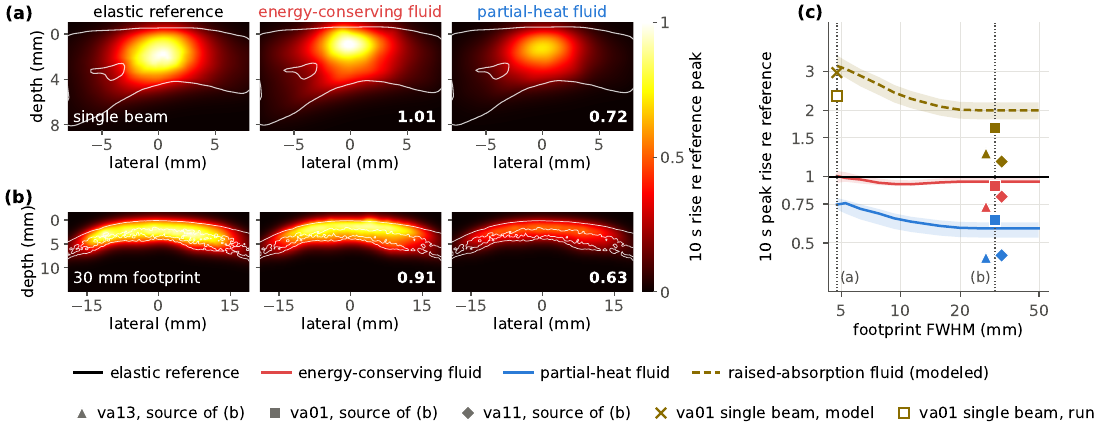}
\caption{(a) Temperature rise after \SI{10}{\second} at va01 under a single beam (footprint FWHM 4.8\,mm) in the elastic
reference, the energy-conserving fluid and the partial-heat fluid, on a section through the beam axis with depth below
the outer table, relative to the peak of the reference. White line, smoothed bone fraction 0.1. Numbers, peak of each
fluid relative to the reference. (b) The same under a planar source with a 30\,mm footprint on a curved slab cut from the
micro-CT. White lines, bone fraction 0.5. (c) Peak rise after \SI{10}{\second} of each fluid relative to the reference
(black line at 1) against the full width at half maximum (FWHM) of a uniform footprint, from superposed single-beam heat
(median and interquartile range, 15 development sites). Symbols near 30\,mm, volume-peak ratios under the source of (b) at
va13 (triangles), va01 (squares) and va11 (diamonds). The raised-absorption fluid ($k=3.85$, dashed) uses a modeled
lateral heat shape, with its single-beam ratio at va01 from this model (cross) and from its run (open square). Dotted
lines, footprints of (a) and (b). The heat of the energy-conserving fluid is continued to full decay with the mean factor
of the development sites.}
\label{fig:aperture}
\end{figure}

This appendix gives the method and the site results of the aperture estimate of \S\ref{sec:res-aperture}. In the
elastic reference the heat deposited after \SI{24}{\micro\second}, 45\% of the total, spreads laterally by a median
3.0\,mm beyond the prompt heat over the 65 vault sites. The store of the energy-conserving fluid spreads its heat about as
far (rms radius 4.9\,mm, compared with 4.8\,mm for the late heat of the reference), whereas the partial-heat and
raised-absorption fluids deposit their heat close to the beam. Superposing the single-beam heat over a wide footprint adds
the late heat of neighboring positions without a new wave simulation. At va01 the peak rise under a single beam is 1.01 of
the reference in the energy-conserving fluid and 0.72 in the partial-heat fluid (Fig.~\ref{fig:aperture}a), and over a
50\,mm footprint these ratios become 0.95 and 0.57. Over the 15 development sites the peak rise per unit incident
intensity grows 2.17 times in the reference and 2.08, 1.69 and 1.33 times in the energy-conserving, partial-heat and
raised-absorption ($k=3.85$) fluids, the last with a modeled lateral heat shape. Most of this growth
is reached at a footprint of about 20\,mm (Fig.~\ref{fig:aperture}c). The reference heat is averaged here over blocks of two cells, so the single-beam ratios are slightly higher than in Fig.~\ref{fig:A-heatmaps}.

The superposition assumes laterally uniform bone and incoherent beams. The bone of the reference slabs ends at
$\pm8$\,mm. Extending it by mirroring to $\pm16$\,mm at va13, va01 and va11 moved the median ratios at a
50\,mm footprint from 0.57 to 0.58 for the partial-heat fluid and from 0.95 to 0.99 for the energy-conserving fluid. It
also let the late heat spread further, so the 3.0\,mm spread is a lower bound.

An elastic reference with a planar source 30\,mm wide on slabs cut from the micro-CT over $\pm25$\,mm, with the true
curvature of the vault, tests the superposition on real bone at va13, va01 and va11. The same fluids ran on the
same slabs (Fig.~\ref{fig:aperture}b). On the beam axis the ratios of the fluids to the reference, given in
\S\ref{sec:res-aperture}, follow the superposition within 0.04 for the energy-conserving fluid and 0.06 for the
partial-heat fluid. The ratio of the raised-absorption fluid lies 0.33 to 0.45 below its superposition, which is
consistent with the modeled lateral shape of its heat overstating its single-beam peak (Fig.~\ref{fig:aperture}c). The peak rise of the
reference itself grows more than the superposition predicts, 2.46 versus 2.28 times the single-beam rise at va01, 2.58
versus 2.17 at va11 and 5.0 versus 1.95 at va13, because the real skull adds hot spots off the axis that a superposition
of translated beams cannot produce. At va13 the hottest point lies at a break in the outer table with 2.3 times the axial rise. The fluids do not reproduce these hot spots, so the volume peaks relative to the reference are 0.73, 0.91
and 0.81 for the energy-conserving fluid, 0.43, 0.63 and 0.44 for the partial-heat fluid and 1.28, 1.66 and 1.17 for the
raised-absorption fluid at va13, va01 and va11. In the volume peak the raised-absorption fluid
is thus closer to the reference than the energy-conserving fluid at va11 and about as close at va13.

\FloatBarrier

\end{appendices}

\end{document}